\documentclass[aps,prl,reprint,superscriptaddress,nofootinbib,longbibliography,floatfix]{revtex4-2}

\usepackage[T1]{fontenc}
\usepackage{lmodern}
\usepackage{amsmath,amssymb,amsthm,bm,mathtools}
\usepackage{braket}
\usepackage{microtype}
\usepackage{graphicx}
\usepackage{hyperref}
\hypersetup{
  hidelinks,
  pdftitle={Quantum State Transport with Finite Thermal Baths},
  pdfauthor={Piotr Cwiklinski}
}

\newcommand{\Tr}{\operatorname{Tr}}
\newcommand{\rank}{\operatorname{rank}}
\newcommand{\id}{\mathbb{I}}
\newcommand{\cE}{\mathcal E}
\newcommand{\cH}{\mathcal H}
\newcommand{\ketbra}[2]{\ket{#1}\!\bra{#2}}

\newtheorem{theorem}{Theorem}
\newtheorem{lemma}{Lemma}
\newtheorem{proposition}{Proposition}
\newtheorem{corollary}{Corollary}

\theoremstyle{remark}
\newtheorem{remark}{Remark}

\begin{document}
\lefthyphenmin=2
\righthyphenmin=3

\title{Quantum State Transport with Finite Thermal Baths}

\author{Piotr {\'C}wikli{\'n}ski}
\affiliation{International Centre for Theory of Quantum Technologies, University of Gda{\'n}sk, ul. prof. Marii Janion 7, 80-309 Gda\'nsk, Poland}

\date{24 December 2026}
\begin{abstract}
Much attention has been devoted to the question of which state transformations are possible for a quantum system in contact with a heat bath. This has led, among other things, to the formulation of a family of second laws of thermodynamics. In obtaining many of these results, however, one allows the heat bath to be arbitrarily large. In experiments, even a single spin can serve as a heat bath. Here, we investigate what limitations the finite size of the heat bath places on the transfer of quantum states. Suppose that by putting a system in contact with such a bath we can induce each of two transitions with probability \(\lambda\). Can we then, with the same probability, transfer an arbitrary superposition of the initial states to the corresponding superposition of the final states? We show that this is possible if and only if the system undergoes the same change of energy in both transitions. For unequal energy changes, we determine the optimal fidelity of the transfer. We also find the optimal heat bath for a given dimension and energy range. Finally, we show that an arbitrarily small detuning of the bath can prevent the transfer altogether and determine how the probability of transfer is recovered when we relax the requirement of exact energy conservation.
\end{abstract}
\maketitle

We consider a quantum system \(S\) in a state \(\rho\) which we can put
in contact with a heat bath \(B\) at temperature \(T\). Initially the
system and bath are in the state \(\rho\otimes\tau_B\), where
\(\tau_B=e^{-\beta H_B}/Z_B\) and \(\beta=(k_{\rm B}T)^{-1}\).
We can perform any unitary operation on the two systems which conserves
their total energy. We thus work within the paradigm of Thermal
Operations~\cite{Janzing2000,Horodecki2013,Brandao2013} (see also the
earlier work of Ruch and Mead~\cite{RuchMead1976} and of
Streater~\cite{Streater1995}).

In studying fundamental limitations on thermodynamical state
transformations, one usually places no restriction on the size of the
heat bath or on its Hamiltonian. This allows one to determine whether
a given state transformation is possible, but tells us little about
the heat bath which we would have to use in order to perform it.
In fact, even for a two-level system, some transformations can only
be approached by increasing both the dimension and the energy range
of the heat bath~\cite{ScharlauMueller2018}.

From an experimental point of view, it is particularly interesting
to ask what can be achieved with a small heat bath whose individual
energy levels we can control. For instance, in experimental studies
of Landauer's principle, the role of the heat bath has been played
by a single nuclear spin~\cite{Peterson2016} as well as by a
vibrational mode of a trapped ion~\cite{Yan2018}. The exchange of
energy between two spins initially prepared in locally thermal
states has also been studied experimentally~\cite{Micadei2019}.
More recently, it has been shown that by changing the magnitude
and phase of the coherences within a system consisting of several
spins, one can even reverse the direction of heat flow between
the system and its environment~\cite{Huang2026}. In superconducting
circuits, one can prepare thermal states of a transmon at different
temperatures and measure the populations of its four lowest energy
levels~\cite{Morstedt2025}.

Here we ask a related question. Suppose that we know which
transitions between energy levels of a system can be induced by
putting it in contact with a given heat bath. What can we then say
about the transfer of a superposition of these levels?

Let \(\ket{s_1},\ket{s_2},\ket{t_1}\) and \(\ket{t_2}\) be four
orthogonal energy eigenstates of \(S\). Suppose we can induce the
transitions \(\ket{s_1}\to\ket{t_1}\) and
\(\ket{s_2}\to\ket{t_2}\), each with probability \(\lambda\).
Can we then, with the same probability, perform the transformation
\[
 a\ket{s_1}+b\ket{s_2}\longrightarrow
 a\ket{t_1}+b\ket{t_2}
\]
for arbitrary \(a\) and \(b\)? We would also have to transfer
the off-diagonal element
\(\bra{s_1}\rho\ket{s_2}=ab^*\).

It is instructive to consider how one could distinguish these
two tasks experimentally. Suppose that we prepare the system in
the state \((\ket{s_1}+\ket{s_2})/\sqrt{2}\). Upon successful
transfer we should find it in the state
\((\ket{t_1}+\ket{t_2})/\sqrt{2}\) with certainty. If, on the
other hand, we transfer the populations and lose all the coherence
between the two levels, we will find it in this state with
probability \(1/2\). In both cases the populations of the final
energy levels are the same. Even the amount of energy transferred
to the heat bath can be the same.

A similar problem arises in the experimental implementation of
autonomous quantum error correction in superconducting
cavities~\cite{Gertler2021,Shirol2026}. In order to correct the
loss of a photon, one has to add a photon to different components
of a superposition while preserving their relative phases.
For instance, in Ref.~\cite{Shirol2026}, the frequencies and
temporal profiles of the photons emitted by the reservoir were
made the same for the different transitions, so that one could
not infer which transition had taken place. In these experiments
the interaction is externally driven. Here we ask to what extent
one can accomplish such a transfer using a finite heat bath and
an energy-conserving unitary alone.

If the system gives up different amounts of energy in the two
transitions, then for any initial energy of the bath its two
final energies are different. On tracing out the bath we therefore
lose the contribution of \(ab^*\) to
\(\bra{t_1}\rho'\ket{t_2}\). If the amounts are the same,
Hu and Ding's simultaneous \(\beta\)-swap transfers the
superposition with certainty using a harmonic
oscillator~\cite{HuDing2019}. What happens when the bath is finite?


For states diagonal in energy, thermomajorization determines which
state transformations are possible in the limit of arbitrary
baths~\cite{Horodecki2013,Egloff2015,LostaglioReview2019}.
One can considerably restrict the control required to perform
these transformations. In Ref.~\cite{Perry2018} it was shown
that, given access to thermal contact, crude operations and a
single auxiliary thermal qubit suffice. This qubit serves as a
memory and in general cannot be dispensed with if no work is
to be expended~\cite{AguilarMemoryless2026}. Here we restrict
also the heat bath itself. We allow no additional qubit and
require that the same operation perform the desired
transformation for every state in a given subspace.

The probabilities of transitions between energy levels restrict
the evolution of coherences~\cite{MarvianModes2014,
LostaglioNatComm2015,Cwiklinski2015,LostaglioPRX2015,
LostaglioMilne2017}. In our example, when both transitions occur
with probability \(\lambda\) under one operation, the coefficient
multiplying \(ab^*\) has modulus at most \(\lambda\).
For a system with more energy levels, several such bounds have
to be attained simultaneously. For a prescribed change of
populations, attaining one of these bounds can preclude attaining
another~\cite{cwiklinski2026limitationsjointcoherencetransfer}.

Here we show that, provided the system undergoes the same change
of energy in each transition, all the bounds required for the
transfer can be attained simultaneously. In particular, the
probability with which we can transfer an arbitrary superposition
is independent of the number of energy levels entering the
superposition. We determine this probability for an arbitrary
finite heat bath and find the optimal bath when both its
dimension and energy range are restricted. We also investigate
how accurately the energy levels of the bath have to be matched
to those of the system, a question of particular importance
when implementing these transformations experimentally.

\begin{figure*}[t]
\centering
\includegraphics[width=.98\textwidth]{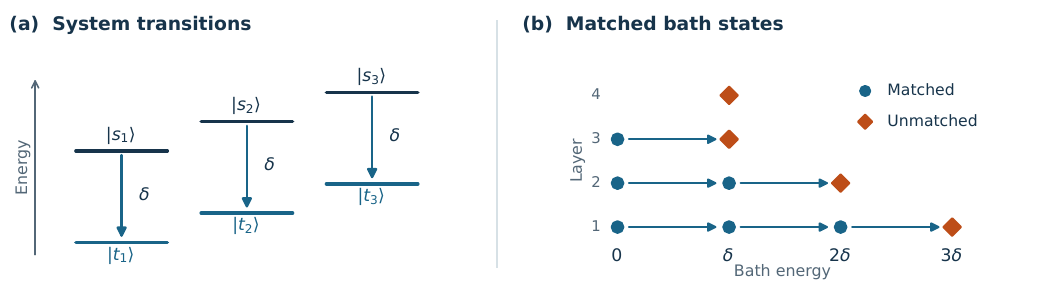}
\caption{\label{fig:transport}(a) The system gives up the same energy
\(\delta\) in each transition. (b) We can use the same bath transitions
for all three components of a superposition. The bath energies have
multiplicities \(3,4,2,1\). Each arrow joins a pair of eigenvectors.
The four diamonds mark initial bath states for which transfer fails.
Only one has the highest energy.}
\end{figure*}

\emph{How much energy can the bath absorb?---}
Let \(H_B=\sum_E E\Pi_E\) and \(g_E=\rank\Pi_E\), taking \(g_E=0\)
for absent energies. Both systems are finite dimensional and
\(0<\beta<\infty\). We consider
\begin{equation}
 \cE(X)=\Tr_B[U(X\otimes\tau_B)U^\dagger],\quad [U,H_S+H_B]=0 .
 \label{eq:TO}
\end{equation}
Identity operators are implicit. Suppose the system makes a given
transition in which it loses energy \(\Delta\). The bath must go from
\(E\) to \(E+\Delta\). The corresponding block of \(U\) is a contraction
of rank at most \(\min(g_E,g_{E+\Delta})\). Its squared singular values
sum to at most this number. Weighting by the Gibbs probability per
eigenvector gives the largest possible transition probability
\begin{equation}
 q_B(\Delta)=\frac{1}{Z_B}\sum_E e^{-\beta E}\min\{g_E,g_{E+\Delta}\}.
 \label{eq:signed-q}
\end{equation}
Interchanging as many pairs as possible attains the bound. Related
bounds and constructions for qubits appear in
Refs.~\cite{ScharlauMueller2018,VomEnde2022,BiswasDatta2024}.
For \(\delta>0\), write \(A_B(\delta)=q_B(\delta)\) and
\(r=e^{-\beta\delta}\). Changing the summation variable gives
\(q_B(-\delta)=rA_B(\delta)\).

\emph{Transport of an unknown state.---}
Let \(\ket{s_j},\ket{t_j}\), \(j=1,\ldots,M\), be \(2M\) orthonormal
energy eigenvectors with \(\Delta_j=E_{s_j}-E_{t_j}\).
Write \(V=\sum_j\ketbra{t_j}{s_j}\), \(P_S=V^\dagger V\) and
\(P_T=VV^\dagger\). We require
\begin{equation}
 P_T\cE(X)P_T=\lambda VXV^\dagger,\qquad X=P_SXP_S .
 \label{eq:transport}
\end{equation}
Measuring \(P_T\) tells us whether we have succeeded without telling
us which transition took place. We neglect the cost of this measurement.
Equation~\eqref{eq:transport} holds also for inputs entangled with another
system~\cite{Alhambra2016,FaistBerta2021}.

\begin{theorem}\label{thm:fixed}
If all \(\Delta_j=\Delta\), the maximum probability of transfer is
\(q_B(\Delta)\). One optimal operation acts on the initial subspace as
\begin{equation}
 \cE(X)=q_B(\Delta)VXV^\dagger+[1-q_B(\Delta)]X .
 \label{eq:optimal-source-channel}
\end{equation}
If two energy changes differ, the maximum probability is zero.
\end{theorem}

Indeed, a single input \(\ket{s_j}\) gives the upper bound. For each
pair \(\ket b,\ket{b'}\) in the construction of
Eq.~\eqref{eq:signed-q}, interchange \(\ket{s_j,b}\) and
\(\ket{t_j,b'}\) for \emph{every} \(j\), leaving all other vectors
unchanged (Fig.~\ref{fig:transport}). The bath ends in the same
state \(\ket{b'}\) whichever component was transferred. Averaging over
initial bath states gives Eq.~\eqref{eq:optimal-source-channel}.
For any smaller probability \(\lambda\) in
Eq.~\eqref{eq:transport}, replace each interchange by a rotation
with \(\sin^2\theta=\lambda/q_B(\Delta)\).
Conversely, different changes of bath energy give orthogonal bath
vectors, eliminating the off-diagonal element required in
Eq.~\eqref{eq:transport}.

To see why the probability is independent of \(M\), write
\(\ket{s_j}=\ket j\ket s\) and \(\ket{t_j}=\ket j\ket t\).
On these subspaces \(H_S=H_{\rm log}\otimes\id+
\id\otimes\Delta\ketbra{s}{s}\), where
\(H_{\rm log}=\sum_j E_{t_j}\ketbra{j}{j}\).
The first system carries the unknown state. Only the second need
interact with the bath.

\emph{How well can we approximate the transfer?---}
Suppose we do not condition on the measurement of \(P_T\).
For a pure state of the system and a reference, supported on
the initial subspace of the system, take the expectation value
of the ideal final projector in the actual output state. Minimize
over inputs and then maximize over the operations in Eq.~\eqref{eq:TO}.
Denote this optimal worst-case entanglement fidelity by \(F_*\).
Group the transitions by their distinct energy changes
\(\Delta_\alpha\), \(\alpha=1,\ldots,k\), and put \(q_\alpha=q_B(\Delta_\alpha)\).

\begin{theorem}\label{thm:classes}
The optimal fidelity is
\begin{equation}
 F_*=\left(\sum_{\alpha=1}^k q_\alpha^{-1}\right)^{-1},
 \label{eq:classes}
\end{equation}
with \(F_*=0\) if any \(q_\alpha=0\).
\end{theorem}

To obtain an upper bound choose one level from each group and
correlate these levels with orthogonal reference states. If their
probabilities are \(p_\alpha\), only terms within each group can
contribute to the overlap, which is at most
\(\sum_\alpha q_\alpha p_\alpha^2\). For positive \(q_\alpha\)
the minimum is attained for \(p_\alpha\) proportional to
\(1/q_\alpha\). Conversely, perform the interchanges of
Theorem~\ref{thm:fixed} separately for each group. They act on
orthogonal subspaces. For any input the overlap is now
precisely the above sum, with \(p_\alpha\) the total probability
in group \(\alpha\). If a transition is impossible we can choose
its initial state alone.

Thus, even when both transitions in our example can be made with
probability arbitrarily close to one, \(F_*\le1/2\) if they release
different amounts of energy. The difference can be arbitrarily
small. We give the corresponding distance between channels in the
End Matter and the full derivations in the Supplemental
Material~\cite{SM}.

\begin{figure*}[t]
\centering
\includegraphics[width=.98\textwidth]{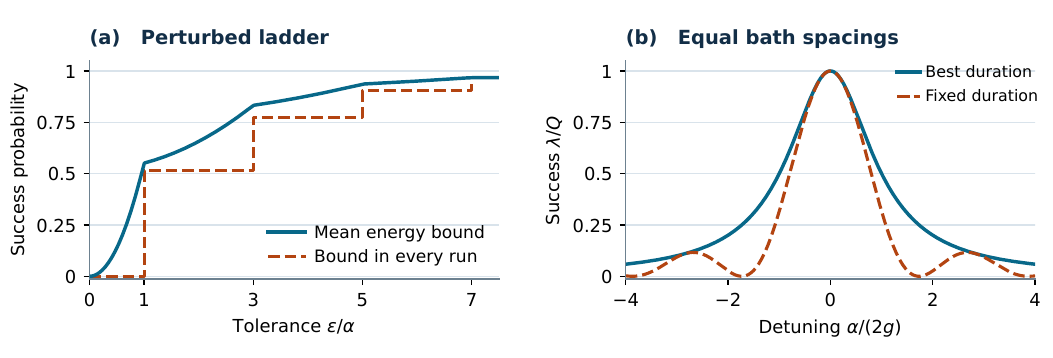}
\caption{\label{fig:detuning}(a) Probability of transferring the
unknown state for a five-level bath with \(b_n=n\delta+\alpha n^2\),
\(\beta\delta=\log 2\). We take \(\alpha,\varepsilon\) to zero at fixed
ratio. The solid line is Eq.~\eqref{eq:crossover}. The dashed line
results from forbidding energy changes larger than \(\varepsilon\)
in every run. (b) A ladder of spacing \(\delta+\alpha\), with \(\delta>8g\).
We divide by the Gibbs weight \(Q\) of all levels except the top.
The pulse duration is optimized separately at each detuning
(solid) or fixed at \(\pi/(2g)\) (dashed).}
\end{figure*}

\emph{How large a heat bath do we need?---}
Suppose now that all transitions release energy \(\delta>0\).
Is failure due simply to finding the bath in its highest energy
level? Consider two bath qubits of gap \(\delta\). When one is
excited, the bath can still absorb \(\delta\). But the orthogonal
states \(\ket{01}\) and \(\ket{10}\) cannot both go to \(\ket{11}\)
while the system undergoes the same transition~\cite{Xuereb2025}.
At \(r=1/2\) the probability of failure is \(1/3\), of which
only \(1/9\) is due to \(\ket{11}\). For the same energies
\(0,\delta,2\delta\) without degeneracy the failure probability is
only \(1/7\).

Read each row of Fig.~\ref{fig:transport}(b) as a ladder. Along a
ladder of length \(L\) only the last state fails. Its conditional
probability is
\begin{equation}
 \eta_L=\frac{e^x-1}{e^{Lx}-1},\qquad x=\beta\delta .
 \label{eq:lad}
\end{equation}
Any bath can be decomposed into such ladders by matching adjacent
energies as above. The total failure probability is a weighted
average of the \(\eta_L\). If the bath has at most \(D\) states and
energy range at most \(W\), then no ladder has more than
\(K=\min\{D,1+\lfloor W/\delta\rfloor\}\) levels. Hence a single
ladder of length \(K\) is optimal. To achieve error at most
\(\eta\), \(0<\eta<1\), we need at least
\begin{equation}
 L_{\min}=\left\lceil
 \frac{\log[1+(e^x-1)/\eta]}{x}\right\rceil
 \label{eq:min}
\end{equation}
states and an energy range of at least \((L_{\min}-1)\delta\).
The same bath attains both bounds.

If the dimension is fixed to be \emph{exactly} \(D\), the answer
changes. For \(W=\delta\) and \(r=1/2\), the optimal probabilities
of success for dimensions two, three and four are \(2/3,1/2,2/3\),
respectively. The third state has nonzero Gibbs probability, but
we need a fourth to form a second pair. We give the optimal
spectrum in the End Matter. Appending an independent bath can
never hurt, since we can leave it untouched.

\emph{How accurately must the energies match?---}
Take a bath with energies
\(b_n=n\delta+\alpha n^2\), \(n=0,\ldots,N\), where \(N\ge1\)
and \(\alpha>0\).
No two levels differ by \(\delta\). Equation~\eqref{eq:signed-q}
therefore gives zero, however small \(\alpha\) is. Can we recover the
probability of transfer by allowing a small change in the total
energy~\cite{Aberg2014,VomEnde2022,Shu2019,Saha2024}?

To make the question precise, replace the commutation condition in
Eq.~\eqref{eq:TO} by
\begin{equation}
 \|[H,U]\|_\infty=\|U^\dagger H U-H\|_\infty
 \le\varepsilon,\qquad H=H_S+H_B .
 \label{eq:budget}
\end{equation}
Thus the absolute change of mean energy is at most \(\varepsilon\)
for \emph{every} initial state of the two systems. The controller
can now supply or absorb energy. A less precise measurement
alone would leave the allowed transitions unchanged.

Write \(p_n(\alpha)=e^{-\beta b_n}/Z_B\) and denote by
\(\lambda_\varepsilon(\alpha)\) the maximum probability in
Eq.~\eqref{eq:transport} under this new condition. For fixed
\(y=\varepsilon/\alpha\) we obtain
\begin{equation}
 \boxed{\displaystyle
 \lim_{\alpha\downarrow0}\lambda_{y\alpha}(\alpha)
 =\sum_{n=0}^{N-1}p_n(0)
 \min\left\{1,\frac{y^2}{(2n+1)^2}\right\}.}
 \label{eq:crossover}
\end{equation}

Indeed, for each \(n<N\), the smallest mismatch is
\(d_n=(2n+1)\alpha\) for sufficiently small \(\alpha\).
Apply \([H,U]\) to \(\ket{s_j,n}\). Its squared norm is at least
\(d_n^2\) times the probability of reaching \(\ket{t_j}\), as
each final bath energy contributes the squared mismatch times
the corresponding probability. This gives an upper bound of
\(\min(1,\varepsilon^2/d_n^2)\). Simultaneously for all \(j\),
rotate each pair \(\ket{s_j,n},\ket{t_j,n+1}\) through an angle
whose sine is \(\min(1,\varepsilon/d_n)\). These rotations obey
Eq.~\eqref{eq:budget}, saturate every such bound and preserve the
superposition on success. The top level contributes at most
\(p_N(\alpha)\varepsilon^2/\delta^2\), which vanishes in the limit.

Consequently, if we first require exact energy conservation and
then let \(\alpha\) tend to zero, we obtain zero. Taking the limits
in the opposite order gives \(1-p_N(0)\). If instead we forbid
changes larger than \(\varepsilon\) in \emph{each} run, a pair
contributes only once \(y\ge2n+1\) [Fig.~\ref{fig:detuning}(a)].

At \(y=2N-1\) we recover the full resonant probability
in the limit. At the same time, if we prepare the system in
its Gibbs state, the trace distance from this state after the
operation is at most \(\tanh(\beta\varepsilon/2)\), which tends
to zero (Supplemental Material, Sec.~SXI).

\emph{An exchange lasting a finite time.---}
Let us now return to the experimental question raised in the
introduction. How does an imperfect matching of the energy
levels affect the probability of transfer and the coherence
of the transferred state? To answer this question, we consider
an explicit interaction between the system and the heat bath
lasting a finite time.

Consider equally spaced bath levels, now separated by
\(\delta+\alpha>0\), where \(\alpha\) can have either sign.
For a time \(t\), couple each pair
\(\ket{s_j,n},\ket{t_j,n+1}\) with matrix element \(g>0\).
In units of \(\hbar=1\), subtracting the mean energy in each pair
leaves the Hamiltonian \(g\sigma_x-\alpha\sigma_z/2\).
Consequently, with \(Q=1-p_N\) for the actual bath and
\(\Omega^2=g^2+\alpha^2/4\),
\begin{equation}
 \lambda(t)=Q\frac{g^2}{\Omega^2}\sin^2(\Omega t),\qquad
 \max_t\lambda(t)=Q\frac{4g^2}{4g^2+\alpha^2}.
 \label{eq:pulse}
\end{equation}
This maximum is over the pulse duration [Fig.~\ref{fig:detuning}(b)].
For this pulse the left-hand side of Eq.~\eqref{eq:budget} is
\(|\alpha|\sqrt{\lambda(t)/Q}\). Indeed, each two-dimensional
block of the commutator has norm equal to \(|\alpha|\) times
the modulus of the transfer amplitude. For an input
in the initial subspace the mean change in bare energy due to
switching the interaction is
\(\alpha\lambda(t)\)~\cite{Shu2019,Guarnieri2020}.

Prepare \((\ket{s_1}+e^{i\varphi}\ket{s_2})/\sqrt2\) and measure the
probability of finding the system in
\((\ket{t_1}+\ket{t_2})/\sqrt2\), accounting for free evolution.
We obtain
\begin{equation}
 p_+(\varphi)=\tfrac12\lambda(t)(1+\cos\varphi).
 \label{eq:fringe}
\end{equation}
At the optimal duration the fringe height divided by \(Q\)
decreases with \(|\alpha|\). The visibility remains one whenever
transfer occurs. For unequal energy losses, uncertainty in the
time of the interaction can reduce the visibility at fixed
transfer probability (End Matter).

Thus, when all energy changes are equal, the same finite
bath transfers an arbitrary superposition as readily as
a single energy eigenstate. How much control over
the bath do we need? For a bath of qubits, could we keep one as
a memory and let the system and this qubit interact only once
with each of the others?

\section*{Acknowledgments}
We thank Pawe{\l} Mazurek, Marcin {\L}obejko, Micha{\l} Studzi\'nski
and Micha{\l} Horodecki for discussions.
This work was carried out under the IRA Programme, project
No.~FENG.02.01-IP.05-0006/23, financed by the FENG Programme 2021--2027,
Priority FENG.02, Measure FENG.02.01, with support from the FNP.

\emph{Data availability.---}
The results are analytical. All plots follow from the formulas and parameters given here.
No experimental data were used.

\emph{AI Use Disclosure.---}
\mbox{OpenAI's} GPT-6.3 Astra and Codex
(GPT-6) assisted with the literature review, article polishing from the author's draft, mathematical and numerical checks. The author specified
the research problem, namely, transport problem effect and asked how detuning affects it and the power of limited baths.
Scientifically, AI assistance included deriving Theorem~\ref{thm:cap} for
\(s>0\) and the results in Secs.~SXI--SXV of the Supplemental
Material. The author takes full responsibility for the content and independently verified all AI-assisted results by direct calculations or numerical checks.

\nocite{YungerHalpern2017,YungerHalpernRenes2016,Wilming2016,Lie2026,GourMajorization2018,Ding2021,Alexander2026,Meroi2026,Yamanouchi2026,Mitsuhashi2026,Faist2026,AlhambraCooling2019,Clivaz2019,Taranto2025,LostaglioETO2018,HackMendl2025,SonNg2024,TarantoMemory2020,Bassman2024,LostaglioKorzekwa2022,Potts2021,Watrous2018}
\bibliography{references}

\clearpage
\onecolumngrid
\begin{center}
\textbf{END MATTER}
\end{center}
\begin{figure}[h!]
\centering
\includegraphics[width=.98\textwidth]{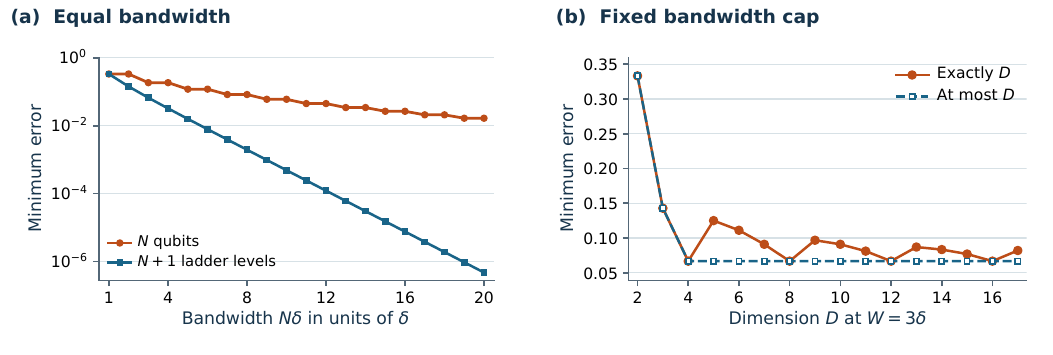}
\caption{\label{fig:performance}Minimum failure probability at
\(r=e^{-\beta\delta}=1/2\). (a) We compare \(N\) qubits with an
\((N+1)\)-level ladder of the same energy range \(N\delta\).
(b) For an energy range of at most \(3\delta\), a four-level
ladder gives an error of \(1/15\). If the dimension must equal
\(D\), this value is attainable only for multiples of four.
Lines join consecutive integers.}
\end{figure}
\twocolumngrid

\emph{Which bath is optimal?---}
Let \(S_L=\sum_{n=0}^{L-1}r^n\), \(S_0=0\) and
\(a_L=S_{L-1}/S_L=1-\eta_L\). The failure probability is
\begin{equation}
 \eta_B=1-A_B(\delta)=
 \frac{\sum_E e^{-\beta E}[g_E-g_{E+\delta}]_+}{Z_B},
 \label{eq:deficit-main}
\end{equation}
where \([v]_+=\max(v,0)\). For each ladder \(I\) of length
\(L_I\) in the construction of Fig.~\ref{fig:transport}(b), let
\(e_I\) be its lowest energy. Then
\begin{equation}
 A_B=\sum_I\pi_I a_{L_I},\quad
 \pi_I=\frac{e^{-\beta e_I}S_{L_I}}{Z_B},\quad D=\sum_I L_I .
 \label{eq:runs}
\end{equation}

\begin{theorem}\label{thm:cap}
Let the energy range be at most \(W\) and the dimension be
\(D=mK+s\), where \(K=\min\{D,1+\lfloor W/\delta\rfloor\}\) and
\(0\le s<K\). The largest probability of success is
\begin{equation}
 A^\star_{D,W}=\frac{mS_{K-1}+zS_{s-1}}{mS_K+zS_s},\qquad
 z=e^{-\beta[W-(s-1)\delta]} ,
 \label{eq:cap}
\end{equation}
where for \(s=0\) both terms containing \(z\) are omitted.
\end{theorem}

Take \(m\) ladders of length \(K\) starting at zero and, if
\(s>0\), one of length \(s\) ending at \(W\).
For \(s=0\), Eq.~\eqref{eq:runs} proves optimality. Otherwise
let \(t\) be the optimum. For a ladder of length \(l\) starting at
\(e\), subtract \(t\) times its contribution to the partition
function from its unnormalized success probability. This gives
\(e^{-\beta e}(S_{l-1}-tS_l)\). The sum has maximum zero. A
positive term is largest at the bottom of the allowed range,
a negative one when the ladder ends at \(W\). Combining two
nonpositive terms into one longer ladder, or filling one to
length \(K\) at the expense of the other, strictly increases
the sum. Transferring a level from the remaining nonpositive
term to any shorter positive ladder does so as well. The
inequalities are given in Sec.~SVI of the Supplemental Material
(SM)~\cite{SM}.

The mean energy need not diverge as \(\eta_B\) tends to zero.
Measure energies from the ground state and let
\(c_\beta=\delta/(e^x-1)\). A ladder starting at zero has mean
\(c_\beta(1-L\eta_L)\). By concavity of
\(u\log[1+(e^x-1)/u]\) and Eq.~\eqref{eq:runs},
\begin{equation}
 \overline E_B\ge c_\beta\left[
 1-\frac{\eta_B}{x}\log\left(1+\frac{e^x-1}{\eta_B}\right)
 \right].
 \label{eq:mean}
\end{equation}
The right-hand side and the ladder mean tend to that of a
harmonic oscillator, \(c_\beta\).

\emph{A bath of qubits.---}
For \(N\) noninteracting qubits of gap \(\delta\) we obtain
\begin{equation}
 A_N^{\rm qb}=\frac{\sum_{n=0}^{N-1}r^n
 \min\{\binom Nn,\binom N{n+1}\}}{(1+r)^N}.
 \label{eq:qubits}
\end{equation}
We allow simultaneous access to all the qubits~\cite{HuScarani2025}.
Related counting arguments occur in polarization transfer
and cooling~\cite{Villazon2021,Lin2024}. Consider a random walk
starting at zero, with probabilities \(1/(1+r)\) and \(r/(1+r)\)
of stepping right and left. Equation~\eqref{eq:qubits} equals the
probability of reaching \(+1\) in at most \(N\) steps. Thus
\(A_{2m}^{\rm qb}=A_{2m-1}^{\rm qb}\). The failure probability
coincides with the error for an initially excited qubit and
a memory of dimension \(m\) in Ref.~\cite{Czartowski2023}
(SM, Sec.~SVII). For fixed \(x>0\),
\begin{equation}
 \lim_{N\to\infty}-\frac1N\log(1-A_N^{\rm qb})
 =\log\cosh(x/2).
 \label{eq:qubit-rate}
\end{equation}
This exponent also occurs in dynamic cooling~\cite{Allahverdyan2011}.
At high temperature it is \(x^2/8+O(x^4)\), whereas the exponent
for the ladder of the same bandwidth is \(x\).

\emph{Distance between channels.---}
Let \(d_*=\min_{\cE}\tfrac12\|\cE\circ\iota_S-\mathcal V\|_\diamond\),
where \(\iota_S\) embeds operators on the source in the system
and \(\mathcal V(X)=VXV^\dagger\). The ideal output projector
on the reference-assisted input of Theorem~\ref{thm:classes}
gives \(d_*\ge1-F_*\). Equality holds if all
\(\Delta_\alpha\ne0\). Indeed, for the pair interchanges, success
changes the bath energy and failure leaves it unaltered. Thus
there is no coherence between the two outcomes. On the target,
the map acts as \(V\) on each group with weight \(q_\alpha\)
and removes the coherences between groups. By Cauchy--Schwarz,
\[
 \operatorname{diag}(q_\alpha)-F_*\mathbf1\mathbf1^\dagger
 \succeq 0 ,
\]
where \(\mathbf1\) is the vector of ones. Hence subtracting
\(F_*\mathcal V\) leaves a completely positive map of trace
\(1-F_*\) on states. The distance is at most \(1-F_*\).
This convex decomposition does not mean that measuring \(P_T\)
recovers the superposition. If one of several energy changes
vanishes, the distance bound can be strict (SM, Sec.~SIV).

\emph{How small a change of energy suffices?---}
Since the successful map has Choi rank at most one and the bath
has full rank, all its Kraus operators are proportional to \(V\).
Consequently
\begin{equation}
 (P_T\otimes\id)U(P_S\otimes\id)=V\otimes C,\quad
 \lambda=\Tr(C\tau_B C^\dagger).
 \label{eq:common-EM}
\end{equation}
From Eq.~\eqref{eq:budget},
\(\|[H_B,C]-\Delta_j C\|_\infty\le\varepsilon\) for each \(j\).
Subtracting the two extreme cases gives, for distinct losses,
\begin{equation}
 \lambda\le\min\left\{1,\frac{4\varepsilon^2}
 {(\Delta_{\max}-\Delta_{\min})^2}\right\}.
 \label{eq:spread-EM}
\end{equation}
For a positive midpoint \(c=(\Delta_{\max}+\Delta_{\min})/2\)
one approaches the bound by using longer and longer ladders of
spacing \(c\), with a common rotation whose sine is the square
root of the right-hand side.

For the perturbed ladder in Fig.~\ref{fig:detuning}(a), put
\(L=(N+1)\delta+\alpha N^2\). If \((2N-1)\alpha\le\delta/2\)
and \(0\le\varepsilon\le\delta^2/(4L)\), the exact finite-error
answer is
\begin{align}
 \lambda_\varepsilon(\alpha)
 &=\sum_{n<N}p_n(\alpha)\min\left\{1,
 \frac{\varepsilon^2}{(2n+1)^2\alpha^2}\right\}\notag\\
 &\quad +p_N(\alpha)\frac{\varepsilon^2}{L^2}.
 \label{eq:finite-EM}
\end{align}
The final term comes from rotating the unused pair
\(\ket{s_j,N},\ket{t_j,0}\) with sine \(\varepsilon/L\).
This rare event lowers the bare energy by \(L\). To see why
one cannot do better, one must account for the final bath states
already used by the forward transitions. The row and column
bounds on the commutator and the contraction property of \(C\)
give the converse (SM, Sec.~SXII).

If each individual energy change is bounded by \(w\), connect
two copies of the bath eigenbasis by edges \(n\to m\) satisfying
\[
 b_m-b_n\in[\Delta_{\max}-w,\Delta_{\min}+w].
\]
The optimum is the largest total initial Gibbs weight of a matching.
Indeed, \(|C_{mn}|^2\) is doubly substochastic and vanishes on
forbidden edges. It is a convex combination of partial permutation
matrices on the allowed edges. Each matching is realized by
interchanges. Already for the perturbed ladder this gives a staircase
in \(w/\alpha\) in the joint limit [Fig.~\ref{fig:detuning}(a)].

\emph{Must we know the detuning?---}
Suppose that the spacings of the bath differ from \(\delta\) by at most
\(d\). Can we use one pulse duration for all pairs? As above,
\(Q\) is the Gibbs weight below the top level. Put
\(\Omega_*=\sqrt{g^2+d^2/4}\). Then
\begin{equation}
 t_*=\frac{\pi}{2\Omega_*},\qquad
 \frac{\lambda(t_*)}{Q}\ge\frac{4g^2}{4g^2+d^2}.
 \label{eq:robust-EM}
\end{equation}
Indeed, for each pair the frequency \(\Omega_n\) satisfies
\(\Omega_n\le\Omega_*\). Since
\(\sin(\pi u/2)\ge u\) for \(0\le u\le1\), the modulus of its
transfer amplitude is at least \(g/\Omega_*\). Averaging gives
Eq.~\eqref{eq:robust-EM}. For a bath with all spacings equal to
\(\delta+d\), Eq.~\eqref{eq:pulse} rules out a better guarantee.
Thus \(t_*\) is optimal in the worst case for rectangular pulses
of the given strength, even if the spacings differ.

\emph{Uncertainty in the time of the interaction.---}
Let the two energy losses be \(c\pm h\), \(0<h<c\), and the
bath spacing be \(c\). Apply the same exchange as in
Eq.~\eqref{eq:pulse}. A displacement \(\tau\) of the pulse
center multiplies the two transfer amplitudes in the interaction
picture by \(e^{\mp ih\tau}\). If \(\tau\) is an unobserved
Gaussian variable of mean zero and variance \(\sigma^2\),
then the interference term in Eq.~\eqref{eq:fringe} is multiplied
by \(\exp(-2\sigma^2 h^2)\). The pulse duration is kept fixed
during the averaging~\cite{XuerebClock2023}. Optimizing that
duration yields the worst-case entanglement fidelity
\begin{equation}
 F_{\rm pulse}=Q\frac{4g^2}{4g^2+h^2}
 \frac{1+e^{-2\sigma^2h^2}}2 .
 \label{eq:clock-EM}
\end{equation}
Here \(Q\) excludes the top level of the bath of spacing \(c\).
The least favorable input has equal weights on the two initial
levels. A controller that supplies the energy difference can
therefore still fail to preserve the phase. Section~SXV of the SM gives the calculation for an arbitrary
reference system.

\clearpage
\onecolumngrid
\setcounter{page}{1}
\renewcommand{\thepage}{S\arabic{page}}
\setcounter{figure}{0}
\renewcommand{\theHfigure}{supp.\arabic{figure}}
\setcounter{equation}{0}
\renewcommand{\theequation}{S\arabic{equation}}
\renewcommand{\theHequation}{S\arabic{equation}}
\setcounter{theorem}{0}
\renewcommand{\thetheorem}{S\arabic{theorem}}
\renewcommand{\theHtheorem}{S\arabic{theorem}}
\setcounter{lemma}{0}
\renewcommand{\thelemma}{S\arabic{lemma}}
\setcounter{proposition}{0}
\renewcommand{\theHproposition}{supp.\arabic{proposition}}
\renewcommand{\theHlemma}{supp.\arabic{lemma}}
\renewcommand{\theHcorollary}{supp.\arabic{corollary}}
\renewcommand{\theproposition}{S\arabic{proposition}}
\setcounter{corollary}{0}
\renewcommand{\thecorollary}{S\arabic{corollary}}
\setcounter{secnumdepth}{2}
\setcounter{section}{0}
\renewcommand{\thesection}{S\Roman{section}}
\renewcommand{\thesubsection}{\Alph{subsection}}
\renewcommand{\theHsection}{supp.\arabic{section}}
\renewcommand{\theHsubsection}{supp.\arabic{section}.\arabic{subsection}}
\begin{center}
{\large\bfseries Supplemental Material for\\[3pt]
Quantum State Transport with Finite Thermal Baths}\\[6pt]
Piotr {\'C}wikli{\'n}ski\\[3pt]
{\small International Centre for Theory of Quantum Technologies, University of Gda\'nsk, Poland}
\end{center}
\noindent\emph{References are numbered as in the Letter.}

In Secs.~SI--SIV we give the proofs of Theorems~\ref{thm:fixed}
and \ref{thm:classes} for a fixed heat bath. In Secs.~SV and SVI we
allow the experimenter to choose the bath and prove
Theorem~\ref{thm:cap}. We then consider a bath consisting of qubits
(Sec.~SVII). In Secs.~SVIII and SIX we treat separately the case
where we wish to transfer just one off-diagonal element. In this
case the two pairs of levels may have a level in common. In Sec.~SX we change the Hamiltonian of the bath. Sections~SXI--SXIII
give the bounds for imperfect energy conservation and the exact
solution for a perturbed ladder. Sections~SXIV and SXV treat an
exchange of finite duration and uncertainty in its starting time.

\section{Thermal operations and the transfer of coherences}\label{sec:geometry}

We use the energy eigenbasis of the system throughout. Both the
system and the heat bath are finite dimensional. We take
\(0<\beta<\infty\) and denote by \(\delta>0\) the energy given up
by the system in a downward transition. Let
\begin{equation}
 H_S=\sum_iE_i\ketbra{i}{i},\qquad
 H_B=\sum_\varepsilon\varepsilon\Pi_\varepsilon,
 \qquad g_\varepsilon=\rank\Pi_\varepsilon,
 \label{eq:S-H}
\end{equation}
and let \(\tau_B=e^{-\beta H_B}/Z_B\).  The joint Hamiltonian is
\(H_{SB}=H_S\otimes\id_B+\id_S\otimes H_B\).

Suppose that we wish to transform one state diagonal in energy
into another. Thermomajorization tells us whether we can do so
to arbitrary accuracy if we are free to choose the heat
bath~\cite{Horodecki2013,ScharlauMueller2018}. Even for a two-level
system the dimension of the bath may have to increase without
bound as the error tends to zero~\cite{ScharlauMueller2018}.
The question of which bath Hamiltonians one can realize in
practice was raised in Ref.~\cite{YungerHalpern2017}.

It is instructive to compare two ways of specifying the bath.
In the example of Yunger Halpern and Renes~\cite{YungerHalpernRenes2016}
[Definition~1 and Theorem~2],
we are given the temperature and chemical potential of a
reservoir with which the system can exchange both energy and
particles. The unitary conserves the total energy and the total
particle number. For states diagonal in the common eigenbasis
the criterion for a transition is then equimajorization.
Here we require conservation of energy alone and are given the
individual energies of the bath and their degeneracies.
For instance, two baths at the same temperature can give
different answers even to the question of whether the system
can lose energy \(\delta\). One of them may have two levels
separated by \(\delta\), while the other has no such pair.

In the study of work extraction one asks how much work can
be obtained with a given probability of failure~\cite{Egloff2015}
or with restricted control of the system Hamiltonian~\cite{Wilming2016}.
Here \(H_S\) is fixed and we have no work storage system.
For the prescribed bath the only freedom in Eq.~\eqref{eq:TO} is the choice of \(U\).
For a characterization of thermal operations by the existence
of a dilation preserving equilibrium see Ref.~\cite{Lie2026}.

Let us first recall a consequence of energy
conservation~\cite{MarvianModes2014,LostaglioPRX2015}.

\begin{lemma}[Covariance]
Every channel of the form
\[
 \cE(X)=\Tr_B[U(X\otimes\tau_B)U^\dagger],
 \qquad [U,H_{SB}]=0,
\]
satisfies
\begin{equation}
 \cE(e^{-itH_S}Xe^{itH_S})
 =e^{-itH_S}\cE(X)e^{itH_S}
 \label{eq:S-covariance}
\end{equation}
for every \(t\in\mathbb R\).
\end{lemma}

\begin{proof}
Since \([H_B,\tau_B]=0\),
\[
 e^{-itH_S}Xe^{itH_S}\otimes\tau_B
 =
 e^{-itH_{SB}}(X\otimes\tau_B)e^{itH_{SB}}.
\]
Commutation of \(U\) with \(H_{SB}\) gives
\[
 \cE(e^{-itH_S}Xe^{itH_S})
 =
 \Tr_B\!\left[
 e^{-itH_{SB}}U(X\otimes\tau_B)U^\dagger e^{itH_{SB}}
 \right].
\]
We can take the operators acting on the system outside the
partial trace, whereas conjugation by \(e^{-itH_B}\) leaves the
partial trace unchanged. This gives Eq.~\eqref{eq:S-covariance}.
\end{proof}

Let us recall how the transition probabilities enter the bound
on a coherence. In terms of the Kraus operators \(\{K_\alpha\}\)
of \(\cE\), the probability of the transition \(\ket x\to\ket{x'}\) is
\begin{equation}
 p_{x'|x}=
 \bra{x'}\cE(\ketbra{x}{x})\ket{x'}
 =
 \sum_\alpha|\bra{x'}K_\alpha\ket{x}|^2.
 \label{eq:S-p}
\end{equation}

\begin{lemma}[Bound on the transfer of a coherence]
For any four energy eigenvectors \(\ket a,\ket b,\ket c,\ket d\)
of the system,
\begin{equation}
 \left|
 \bra{c}\cE(\ketbra{a}{b})\ket{d}
 \right|
 \le\sqrt{p_{c|a}p_{d|b}}.
 \label{eq:S-endpoint}
\end{equation}
\end{lemma}

\begin{proof}
The left-hand side is
\[
 \left|
 \sum_\alpha
 \bra{c}K_\alpha\ket{a}
 \overline{\bra{d}K_\alpha\ket{b}}
 \right|.
\]
By the Cauchy--Schwarz inequality this is at most
\[
 \left(\sum_\alpha|\bra{c}K_\alpha\ket{a}|^2\right)^{1/2}
 \left(\sum_\alpha|\bra{d}K_\alpha\ket{b}|^2\right)^{1/2},
\]
which equals the right-hand side of Eq.~\eqref{eq:S-endpoint}.
\end{proof}

In particular, for the two transitions considered at the beginning
of the Letter, \(p_{t_1|s_1}=p_{t_2|s_2}=\lambda\). If the transfer
is to preserve the superposition, we have to attain equality in
Eq.~\eqref{eq:S-endpoint}. It will be useful to recall when this is possible.

\begin{proposition}[Equality in Eq.~\eqref{eq:S-endpoint}]
For an orthonormal basis \(\{\ket{\alpha}\}\) of an auxiliary
space, put
\[
 \ket{e_{c|a}}=\sum_\alpha\bra{c}K_\alpha\ket{a}\ket{\alpha},
 \qquad
 \ket{e_{d|b}}=\sum_\alpha\bra{d}K_\alpha\ket{b}\ket{\alpha}.
\]
If \(p_{c|a}p_{d|b}>0\), equality in Eq.~\eqref{eq:S-endpoint} holds if and
only if these two vectors are linearly dependent.
\end{proposition}

\begin{proof}
Their inner product is
\[
 \braket{e_{d|b}|e_{c|a}}
 =
 \bra{c}\cE(\ketbra{a}{b})\ket{d},
\]
and their squared norms are \(p_{c|a}\) and \(p_{d|b}\),
respectively. The result follows from the condition for equality
in the Cauchy--Schwarz inequality.
\end{proof}

Notice that for equality in modulus the two normalized vectors
can differ by a phase. For the transformation in Eq.~\eqref{eq:transport}
we have to preserve also the relative phases of all the amplitudes.

For a nondegenerate system Hamiltonian, a given input state and a given transition matrix, the bounds on
the output coherences in a given mode can be saturated
simultaneously by a time-translation covariant channel [Theorem~2 of
Ref.~\cite{LostaglioMilne2017}]. Can such a channel be realized
by a thermal operation? Even if we require that it preserve
the Gibbs state~\cite{GourMajorization2018}, the answer can be
negative~\cite{Ding2021,cwiklinski2026limitationsjointcoherencetransfer}.
There are even families of covariant Gibbs-preserving channels
for which the work required for exact implementation grows
without bound~\cite{Alexander2026}. We therefore have to exhibit
a unitary on the system and the given bath which attains all
the bounds we need.

\section{Bounds on transition probabilities}

To bound the probability of a transition we have to count how
many orthogonal states of the bath can absorb the energy given
up by the system. We first recall two simple facts which we use
here and in Sec.~\ref{sec:pairs}.

\begin{lemma}
For two orthogonal projections \(P\) and \(Q\) on a
finite-dimensional Hilbert space,
\begin{equation}
 0\le\Tr(PQ)\le\min\{\rank P,\rank Q\}.
 \label{eq:S-projection}
\end{equation}
\end{lemma}

\begin{proof}
Since \(0\le QPQ\le Q\),
\[
 \Tr(PQ)=\Tr(QPQ)\le\Tr Q=\rank Q.
\]
Interchanging \(P\) and \(Q\) gives
\(\Tr(PQ)\le\rank P\).  Positivity follows from
\(\Tr(PQ)=\Tr(QPQ)\ge0\).
\end{proof}

\begin{lemma}[Extension to an energy-conserving unitary]
Let \(\cH_S\otimes\cH_B=\bigoplus_E\cH_E\), where \(\cH_E\) is the
subspace of total energy \(E\). If on a subspace
\(\mathcal D_E\subseteq\cH_E\) we specify an isometry \(V_E\) with
range \(\mathcal R_E\subseteq\cH_E\), then \(\bigoplus_EV_E\)
extends to a unitary commuting with the total Hamiltonian.
\end{lemma}

\begin{proof}
For each \(E\) we complete an orthonormal basis of \(\mathcal D_E\)
and its image under \(V_E\) to two orthonormal bases of \(\cH_E\).
The unitary taking the first basis to the second agrees with \(V_E\)
on \(\mathcal D_E\). Taking the direct sum of these unitaries over
\(E\) gives the desired transformation.
\end{proof}

\begin{lemma}[Probability of a downward transition]
Let \(E_s-E_t=\delta>0\).  Every thermal operation implemented with the bath
in Eq.~\eqref{eq:S-H} satisfies
\begin{equation}
 p_{t|s}\le A_B(\delta).
 \label{eq:S-population}
\end{equation}
\end{lemma}

\begin{proof}
For each bath energy \(\varepsilon\), put
\[
 P_{s,\varepsilon}=\ketbra{s}{s}\otimes\Pi_\varepsilon,
 \qquad
 P_{t,\varepsilon+\delta}
 =\ketbra{t}{t}\otimes\Pi_{\varepsilon+\delta}.
\]
Energy conservation implies
\begin{equation}
 p_{t|s}=
 \frac1{Z_B}\sum_\varepsilon e^{-\beta\varepsilon}
 \Tr\!\left[
 P_{t,\varepsilon+\delta}
 U P_{s,\varepsilon}U^\dagger
 \right].
 \label{eq:S-pop-projection}
\end{equation}
Since conjugation by \(U\) preserves the rank of a projection,
the two projections in each trace have ranks \(g_{\varepsilon+\delta}\)
and \(g_\varepsilon\), respectively. Hence by Eq.~\eqref{eq:S-projection},
\[
 \Tr\!\left[
 P_{t,\varepsilon+\delta}
 U P_{s,\varepsilon}U^\dagger
 \right]
 \le\min\{g_\varepsilon,g_{\varepsilon+\delta}\}.
\]
Summing proves Eq.~\eqref{eq:S-population}.
\end{proof}

\section{Transfer of an arbitrary state with a given heat bath}
\label{sec:notes-transport-audit}

For a state diagonal in energy one can ask how much population
can be concentrated on a given set of energy
levels~\cite{Meroi2026}. This alone would not tell us how well
we can transfer a superposition. For instance, dephasing the
final state leaves this probability unchanged but destroys
the coherence in the example of the Letter.

When finding the maximum probability of transforming one state
into another~\cite{Alhambra2016}, we can choose the operation
knowing the input. The two states are also specified when
one asks for the asymptotic rate of conversion of many copies
of one into copies of the other~\cite{Brandao2013,Yamanouchi2026,Mitsuhashi2026}.
In Theorem~\ref{thm:fixed} we have one copy of an unknown
state. We must find one unitary which works for every input
and uses only the bath specified in Eq.~\eqref{eq:TO}.

As in the Letter, for \(2M\)
orthonormal energy eigenvectors \(\ket{s_j},\ket{t_j}\), let
\[
 P_S=\sum_{j=1}^M\ketbra{s_j}{s_j},\qquad
 P_T=\sum_{j=1}^M\ketbra{t_j}{t_j},\qquad
 V=\sum_{j=1}^M\ketbra{t_j}{s_j}.
\]
Then \(P_SP_T=0\), \(V^\dagger V=P_S\), and \(VV^\dagger=P_T\).
The two subspaces may contain states of the same energy.
We are looking for a single operation satisfying
\begin{equation}
 P_T\mathcal E(X)P_T=\lambda VXV^\dagger
 \quad\text{for every }X=P_SXP_S.
 \label{eq:notes-exact-transport}
\end{equation}
It is enough to require Eq.~\eqref{eq:notes-exact-transport} for
density matrices, since their complex linear span contains all
operators on the initial subspace.

\begin{proposition}[Necessity of equal energy differences]
\label{prop:notes-shift-necessity}
If a covariant channel satisfies Eq.~\eqref{eq:notes-exact-transport}
for some \(\lambda>0\), there exists \(\Delta\in\mathbb R\) such that
\begin{equation}
 E_{s_j}-E_{t_j}=\Delta\quad(1\le j\le M).
 \label{eq:notes-common-shift}
\end{equation}
\end{proposition}
\begin{proof}
Since \(P_T\) is a sum of projections onto energy eigenvectors,
\([P_T,H_S]=0\), also in the presence of degeneracies. Applying
Eq.~\eqref{eq:S-covariance} to \(X_{jk}=\ketbra{s_j}{s_k}\) and
projecting onto the final subspace we get
\begin{align*}
 e^{-it(E_{s_j}-E_{s_k})}\lambda\ketbra{t_j}{t_k}
 &=P_T\mathcal E(e^{-itH_S}X_{jk}e^{itH_S})P_T\\
 &=e^{-itH_S}P_T\mathcal E(X_{jk})P_Te^{itH_S}\\
 &=e^{-it(E_{t_j}-E_{t_k})}\lambda\ketbra{t_j}{t_k}.
\end{align*}
Since \(\lambda>0\), the two exponentials must be equal for all \(t\).
Differentiating at \(t=0\) and rearranging we get
\(E_{s_j}-E_{t_j}=E_{s_k}-E_{t_k}\). Thus we can take
\(\Delta=E_{s_1}-E_{t_1}\) in Eq.~\eqref{eq:notes-common-shift}.
\end{proof}

To include transitions in both directions, let us write
\begin{equation}
 q_B(\Delta)=\frac1{Z_B}\sum_\varepsilon e^{-\beta\varepsilon}
 \min\{g_\varepsilon,g_{\varepsilon+\Delta}\},
 \qquad \Delta\in\mathbb R.
 \label{eq:notes-signed-q}
\end{equation}
Replacing the minimum by \(g_\varepsilon\) gives the partition
function in the numerator, so \(0\le q_B(\Delta)\le1\).
In particular, for \(\delta>0\),
\begin{equation}
 q_B(\delta)=A_B(\delta),\qquad q_B(0)=1,\qquad
 q_B(-\delta)=e^{-\beta\delta}A_B(\delta).
 \label{eq:notes-directional-q}
\end{equation}
For \(\Delta=0\) the two degeneracies are equal. To obtain the
probability for a transition in which the system gains energy
\(\delta\), we change the summation variable to
\(\xi=\varepsilon-\delta\), which gives
\[
 q_B(-\delta)=\frac1{Z_B}\sum_\xi e^{-\beta(\xi+\delta)}
 \min\{g_{\xi+\delta},g_\xi\}=e^{-\beta\delta}A_B(\delta).
\]

\begin{lemma}[Probability of a transition in either direction]
\label{lem:notes-signed-population}
If \(\ket s,\ket t\) are normalized system energy eigenvectors with
\(E_s-E_t=\Delta\), every admissible channel satisfies
\[
 \bra t\mathcal E(\ketbra ss)\ket t\le q_B(\Delta).
\]
\end{lemma}
\begin{proof}
For each \(\varepsilon\), define the projections
\(P_\varepsilon=\ketbra ss\otimes\Pi_\varepsilon\) and
\(Q_\varepsilon=\ketbra tt\otimes\Pi_{\varepsilon+\Delta}\).
If the system goes from \(\ket s\) to \(\ket t\), the energy of
the bath must change from \(\varepsilon\) to \(\varepsilon+\Delta\).
We thus have
\[
 \bra t\mathcal E(\ketbra ss)\ket t
 =\frac1{Z_B}\sum_\varepsilon e^{-\beta\varepsilon}
 \Tr[Q_\varepsilon U P_\varepsilon U^\dagger].
\]
As in Sec.~SII, Eq.~\eqref{eq:S-projection} bounds the trace by
\(\min\{g_\varepsilon,g_{\varepsilon+\Delta}\}\), irrespective
of the sign of \(\Delta\). Summing over the energies of the bath
gives the desired inequality, also for \(\Delta=0\).
\end{proof}

\begin{theorem}[Probability of exact transfer]
\label{thm:notes-exact-classification}
If the energy differences \(E_{s_j}-E_{t_j}\) are not all equal,
the largest \(\lambda\) in Eq.~\eqref{eq:notes-exact-transport}
is zero. If all of them are equal to \(\Delta\), the maximum is
\(q_B(\Delta)\) and is attained by a thermal operation for which
\begin{equation}
 \mathcal E(X)=q_B(\Delta)VXV^\dagger+[1-q_B(\Delta)]X
 \quad(X=P_SXP_S).
 \label{eq:notes-signed-channel}
\end{equation}
\end{theorem}
\begin{proof}
The first assertion follows from
Proposition~\ref{prop:notes-shift-necessity}, since for \(U=\id\)
we have \(\lambda=0\) by orthogonality of the two subspaces.

Suppose now that all the energy differences are equal to \(\Delta\).
Putting \(X=\ketbra{s_j}{s_j}\) in Eq.~\eqref{eq:notes-exact-transport}
and using Lemma~\ref{lem:notes-signed-population} we get
\(\lambda\le q_B(\Delta)\). We will show that we can saturate
this bound for every \(j\) and at the same time transfer the
off-diagonal elements with the same factor.

Let \(\Delta\ne0\). For each \(\varepsilon\) we choose subspaces
\(\mathcal S_\varepsilon\subseteq\Pi_\varepsilon\cH_B\) and
\(\mathcal T_{\varepsilon+\Delta}\subseteq
\Pi_{\varepsilon+\Delta}\cH_B\), each of dimension
\(m_\varepsilon=\min(g_\varepsilon,g_{\varepsilon+\Delta})\).
Let \(W_\varepsilon:\mathcal S_\varepsilon\to
\mathcal T_{\varepsilon+\Delta}\) map an orthonormal basis of
the first subspace onto one of the second, and let it be zero
on the orthogonal complement of \(\mathcal S_\varepsilon\). Put
\[
 W=\sum_\varepsilon W_\varepsilon,\quad Q=W^\dagger W,
 \quad R=WW^\dagger,\quad P_\perp=\id-P_S-P_T.
\]
Here \(Q\) and \(R\) project onto the initial and final subspaces
of the bath used in the transfer. Although these two subspaces may
overlap, the initial subspaces for distinct \(\varepsilon\)'s are
orthogonal, as are the final ones. Thus \(WQ=RW=W\) and
\([H_B,W]=\Delta W\), whereas \(Q\) and \(R\) commute with \(H_B\).
We now interchange the corresponding states of the system and
bath and leave all the remaining states of the basis unchanged.
Explicitly, we take
\begin{align}
 U={}&V\otimes W+V^\dagger\otimes W^\dagger
 +P_S\otimes(\id-Q)\nonumber\\
 &+P_T\otimes(\id-R)+P_\perp\otimes\id.
 \label{eq:notes-signed-unitary}
\end{align}
To see that \(U\) is unitary, notice that \(V\otimes W\) maps
the range of \(P_S\otimes Q\) isometrically onto that of
\(P_T\otimes R\). These spaces are orthogonal since \(P_SP_T=0\).
On their sum \(U\) interchanges the two spaces by means of this
isometry and its adjoint, and on the orthogonal complement it is
the identity. Furthermore, \([H_S,V]=-\Delta V\), so that
\([H_{SB},V\otimes W]=0\). The adjoint and the three projections
in Eq.~\eqref{eq:notes-signed-unitary} also commute with \(H_{SB}\).

For an initial state of the system in the range of \(P_S\), only
\(V\otimes W\) and \(P_S\otimes(\id-Q)\) act nontrivially. Since
\([\tau_B,Q]=0\), the cross term contains
\(W\tau_B(\id-Q)=WQ\tau_B(\id-Q)=0\), and similarly for its adjoint.
Thus for any \(X=P_SXP_S\) we have
\[
 \mathcal E(X)=\Tr(Q\tau_B)VXV^\dagger+
 \Tr[(\id-Q)\tau_B]X.
\]
The probability that the bath is initially in the range of \(Q\)
is \(\Tr(Q\tau_B)=Z_B^{-1}\sum_\varepsilon
e^{-\beta\varepsilon}m_\varepsilon=q_B(\Delta)\), which gives
Eq.~\eqref{eq:notes-signed-channel}.

For \(\Delta=0\) we need not use the bath at all. Taking
\(W=Q=R=\id_B\) gives \(U=(V+V^\dagger+P_\perp)\otimes\id_B\).
As \([H_S,V]=0\), this interchange conserves energy and the
transfer takes place with certainty.
\end{proof}

\begin{corollary}[Error without conditioning on a measurement]
\label{cor:notes-diamond}
Let all the energy differences be equal to \(\Delta\). As in
the Letter, we denote the inclusion of operators on the initial
subspace into the full system by \(\iota_S\) and put
\(\mathcal V(X)=V\iota_S(X)V^\dagger\). Then
\begin{equation}
 \min_{\mathcal E}\frac12\|\mathcal E\circ\iota_S-
 \mathcal V\|_\diamond=1-q_B(\Delta).
 \label{eq:notes-diamond}
\end{equation}
We minimize over all admissible channels. In particular, we do
not impose Eq.~\eqref{eq:notes-exact-transport} in this minimization.
\end{corollary}
\begin{proof}
Consider the initial state \(\ket{s_j}\). The ideal final state
is \(\sigma=\ketbra{t_j}{t_j}\), while the actual one is
\(\rho=\mathcal E(\ketbra{s_j}{s_j})\). Consider the measurement
of \(P=\ketbra{t_j}{t_j}\). Indeed, writing
\(\rho-\sigma=A_+-A_-\) in terms of its positive and negative
parts we have \(\Tr A_+=\Tr A_-=\tfrac12\|\rho-\sigma\|_1\).
Since \(0\le P\le\id\),
\(-\Tr[P(\rho-\sigma)]\le\Tr(PA_-)\le\Tr A_-\), so that
\[
 \tfrac12\|\rho-\sigma\|_1\ge
 1-\bra{t_j}\rho\ket{t_j}\ge1-q_B(\Delta),
\]
where we used Lemma~\ref{lem:notes-signed-population}.
As this is one of the states over which we optimize in the
definition of the diamond distance, we have proved the lower
bound in Eq.~\eqref{eq:notes-diamond}.

The channel in Eq.~\eqref{eq:notes-signed-channel} satisfies
\[
 \mathcal E\circ\iota_S-\mathcal V
 =[1-q_B(\Delta)](\iota_S-\mathcal V).
\]
For any operator \(Y\) on the initial subspace and a reference
system, the two diagonal blocks of
\([(\iota_S-\mathcal V)\otimes\operatorname{id}_R](Y)\) are
isometrically equivalent to \(Y\) and \(-Y\), respectively.
Since they have orthogonal supports, their trace norms add up to
\(2\|Y\|_1\). Hence \(\|\iota_S-\mathcal V\|_\diamond=2\), which
proves equality in Eq.~\eqref{eq:notes-diamond} for either sign of
\(\Delta\), as well as for \(\Delta=0\).
\end{proof}

\subsection{An interaction which realizes the transfer}

We can also give an interaction Hamiltonian which implements the
interchanges used in the proof. In units in which \(\hbar=1\), let
\[
 G=V\otimes W+V^\dagger\otimes W^\dagger,\qquad
 P_{\rm m}=P_S\otimes Q+P_T\otimes R.
\]
Then \([G,H_{SB}]=0\), \(G^2=P_{\rm m}\), and \(G^3=G\), whence
\[
 e^{-i\theta G}
 =\id+(\cos\theta-1)P_{\rm m}-i\sin\theta\,G.
\]
In the interaction picture, a coupling \(gG\), with \(g>0\), applied
for \(t=\pi/(2g)\) gives \(\id-P_{\rm m}-iG\).
The only difference from Eq.~\eqref{eq:notes-signed-unitary} is that
the interchanged vectors acquire a common phase \(-i\). This phase
cancels on tracing out the bath, since the cross terms between
interchanged and unchanged vectors vanish. In the Schr\"odinger
picture we must also account for the free evolution of the system
when comparing the result with \(\mathcal V\). We assume here that
we can implement \(gG\) on resonance.

\section{Approximate transfer for unequal energy differences}
\label{sec:classes}

We now prove Theorem~\ref{thm:classes}. The transitions in each
group \(\alpha\) involve the same change \(\Delta_\alpha\) in the
energy of the bath. We can thus preserve all the coherences within
a group upon successful transfer. The difficulty arises when
the initial state has coherences between different groups.
Let \(P_\alpha\) project onto the initial levels in group \(\alpha\)
and put \(V_\alpha=VP_\alpha\), \(q_\alpha=q_B(\Delta_\alpha)\).
Write \(h=(\sum_\alpha q_\alpha^{-1})^{-1}\), with \(h=0\) if
any \(q_\alpha=0\).

\subsection{Optimal worst-case entanglement fidelity}

It is important that our transformation preserve correlations
with a reference system. A similar requirement arises in
determining the work cost of implementing a quantum
channel~\cite{FaistBerta2021}. Reproducing the state of the
system alone need not suffice to reproduce these
correlations~\cite{Faist2026}.

For a pure state \(\ket\psi\) of the initial subspace and a
reference system \(R\), write \(\psi=\ketbra{\psi}{\psi}\) and put
\[
 F(\cE,\psi)=\bra{\psi_V}(\cE\otimes\operatorname{id}_R)(\psi)
 \ket{\psi_V},\qquad \ket{\psi_V}=(V\otimes\id_R)\ket\psi .
\]
Here \(\operatorname{id}_R\) is the identity channel. By the
Schmidt decomposition the dimension of \(R\) need not exceed \(M\).
We wish to find \(F_*=\max_\cE\min_\psi F(\cE,\psi)\).
Both extrema are attained since the unitary group commuting with
\(H_{SB}\) and the set of pure states are compact.

To obtain an upper bound it suffices to take one initial level
\(j_\alpha\) from each group. Let \(\{\ket{\alpha}_R\}\) be mutually
orthogonal unit vectors. For any probability distribution \(p\),
consider the state
\[
 \ket{\psi_p}=\sum_\alpha\sqrt{p_\alpha}\ket{s_{j_\alpha}}\ket{\alpha}_R .
\]
By orthogonality of the states of \(R\), the term proportional to
\(p_\alpha p_\nu\) in the fidelity contains the matrix element
\(\bra{t_{j_\alpha}}\cE(\ketbra{s_{j_\alpha}}{s_{j_\nu}})\ket{t_{j_\nu}}\).
As in the proof of Proposition~\ref{prop:notes-shift-necessity},
this vanishes unless \(\Delta_\alpha=\Delta_\nu\). Hence by
Lemma~\ref{lem:notes-signed-population},
\begin{equation}
 F(\cE,\psi_p)=\sum_\alpha p_\alpha^2
  p_{t_{j_\alpha}|s_{j_\alpha}}\le\sum_\alpha q_\alpha p_\alpha^2 .
 \label{eq:tag-overlap}
\end{equation}
When all \(q_\alpha>0\), Cauchy--Schwarz gives
\(1\le(\sum_\alpha q_\alpha p_\alpha^2)(\sum_\alpha q_\alpha^{-1})\).
Thus the minimum of the right-hand side of Eq.~\eqref{eq:tag-overlap}
is \(h\) and is attained for \(p_\alpha=h/q_\alpha\). If some
\(q_\alpha=0\), we take \(p_\alpha=1\) for this group and the
fidelity vanishes. In either case, projecting onto \(\ket{\psi_V}\)
distinguishes the actual output from the ideal one with a difference
in probabilities of at least \(1-h\). Thus \(d_*\ge1-h\).

Let us now show that we can attain the fidelity \(h\). For each group of
levels we choose the unitary in Eq.~\eqref{eq:notes-signed-unitary},
with bath partial isometry \(W_\alpha\) and initial projection
\(Q_\alpha=W_\alpha^\dagger W_\alpha\). The same bath eigenvector
can be used in several groups, since the corresponding system
subspaces are orthogonal. Taking the direct sum on the system, we
obtain the following isometry on the initial subspace
\[
 \sum_\alpha\bigl[V_\alpha\otimes W_\alpha+
 P_\alpha\otimes(\id-Q_\alpha)\bigr].
\]
For \(\alpha\ne\nu\) the bath ends up at two different energies,
so \(\Tr(W_\alpha\tau_B W_\nu^\dagger)=0\). For \(\alpha=\nu\)
the same trace is \(q_\alpha\). Thus
\begin{equation}
 P_T\cE(X)P_T=\sum_\alpha q_\alpha V_\alpha X V_\alpha^\dagger .
 \label{eq:class-target}
\end{equation}
For an arbitrary initial state \(\ket\psi\) the fidelity is now
\(\sum_\alpha q_\alpha p_\alpha^2\), with
\(p_\alpha=\bra\psi(P_\alpha\otimes\id_R)\ket\psi\).
Minimizing over these probabilities again gives \(h\), so \(F_*=h\).

\subsection{When is the bound on the diamond distance attained?}

Suppose that \(\Delta_\alpha\ne0\) for every \(\alpha\) and \(h>0\).
If the transfer takes place, the energy of the bath changes, while
if it fails, it remains the same. In fact, the off-diagonal terms
between the initial and final subspaces contain
\(\Tr[W_\alpha\tau_B(\id-Q_\nu)]\), which vanishes since
\(W_\alpha\) changes the energy by \(\Delta_\alpha\) and
\(\tau_B(\id-Q_\nu)\) commutes with \(H_B\). Thus the channel is a sum
of the map in Eq.~\eqref{eq:class-target} and a completely positive
map with output in the initial subspace. For any complex vector \(v\),
\[
 h\left|\sum_\alpha v_\alpha\right|^2
 \le\sum_\alpha q_\alpha|v_\alpha|^2 .
\]
Thus \(C=\operatorname{diag}(q_\alpha)-h\mathbf1\mathbf1^\dagger\)
is positive semidefinite. Factoring \(C\) gives a Kraus representation
of \(\sum_{\alpha,\nu}C_{\alpha\nu}V_\alpha X V_\nu^\dagger\).
It follows that \(\cE\circ\iota_S-h\mathcal V\) is completely positive.
On a state its trace is \(1-h\). For \(h<1\) we can therefore
write the channel as \(h\mathcal V+(1-h)\mathcal N\), with
\(\mathcal N\) a channel. This gives \(d_*\le1-h\) and hence
equality. For \(h=0\) the lower bound is already one. For a finite
bath at a positive temperature \(h=1\) is possible only for a
single group with \(\Delta=0\), which we treated in Sec.~SIII.

It is important here to distinguish this convex decomposition from
the result of a measurement of \(P_T\). For two different energy
changes, even if the system is found in the final subspace, the
coherence between the corresponding groups has been lost, as can
be seen from Eq.~\eqref{eq:class-target}.

\subsection{What happens if one of the energy differences is zero?}

Consider four orthogonal system vectors with energies
\(E_{s_0}=E_{t_0}=0,\ E_{s_1}=4\delta,\ E_{t_1}=3\delta\)
and no other levels. Let the bath be a qubit of gap \(\delta\),
with ground probability \(p=1/(1+r)\). Then
\(q_0=1,\ q_1=p,\ h=p/(1+p)\).
We show that every admissible channel has normalized diamond
error strictly larger than \(1-h\).

For the state \(\sqrt{u_0}\ket{s_0,0_R}+\sqrt{u_1}\ket{s_1,1_R}\)
take \(u_0=h\) and \(u_1=h/p\). If the distance were \(1-h\), both
transition probabilities in Eq.~\eqref{eq:tag-overlap} would have
to attain their upper bounds, since \(u_0,u_1>0\). The two states
of the bath occur with nonzero probability. Hence, up to phases,
energy conservation and saturation of the bounds require
\[
 \ket{s_0,b}\longmapsto\ket{t_0,b}\quad(b=0,1),\qquad
 \ket{s_1,0}\longmapsto\ket{t_1,1},\qquad
 \ket{s_1,1}\longmapsto\ket{s_1,1}.
\]
The last vector spans the subspace of highest total energy.
Thus the final state \(\sigma\) has an off-diagonal element of
modulus \((1-p)\sqrt{u_0u_1}\) between \(\ket{t_0,0_R}\) and
\(\ket{s_1,1_R}\), whereas the element between \(\ket{t_1,1_R}\)
and \(\ket{s_1,1_R}\) vanishes. Denoting by \(P\) the projection
onto the ideal final state we see that \([P,\sigma]\ne0\).

Now any \(L\) attaining the maximum in
\(\tfrac12\|P-\sigma\|_1=\max_{0\le L\le\id}\Tr[L(P-\sigma)]\)
must act as the identity on the positive eigenspace of \(P-\sigma\)
and vanish on the negative one. Hence \(L\) must commute with
\(P-\sigma\). Taking \(L=P\) gives \(1-h\), but cannot attain the
maximum. This contradicts our assumption. Since the minimum over
unitaries is attained, \(d_*>1-h\).

We can see the role of this remaining coherence by adding a qubit
with zero Hamiltonian to the bath. This doubles all the degeneracies
without changing any \(q_\alpha\). The qubit is initially maximally
mixed. After performing the interchanges, we apply \(\id-2P_S\) to
the system conditional on the qubit being in state \(\ket1\).
Tracing out the qubit removes just the coherences between the two
subspaces in the output, leaving Eq.~\eqref{eq:class-target} unchanged.
We can now apply the argument of the preceding subsection and obtain
\(d_*=1-h\). Thus two baths with the same \(q_\alpha\)'s can give
different minimum errors.

\section{Which heat bath is optimal for a given dimension?}\label{sec:optimalD}

We first fix the dimension of the bath and allow its energies to
be arbitrary. Recall that for a nondegenerate ladder of \(L\) levels
the probability of transfer depends only on \(L\) and on
\(r=e^{-\beta\delta}\in(0,1)\). We denote it by
\begin{equation}
 a_L(r)=\frac{1-r^{L-1}}{1-r^L},\qquad a_1(r)=0.
 \label{eq:S-aL}
\end{equation}

We will show that the probability for an arbitrary bath is an
average of such probabilities. To this end, let us arrange the
states of the bath as in Fig.~\ref{fig:transport}(b). Starting with
the lowest energy \(\varepsilon_0\), we look for levels of energy
\(\varepsilon_0+\delta,\varepsilon_0+2\delta,\ldots\) until the
first of these is missing. Repeating this procedure with the levels
left over we obtain sets of energies of the form
\[
 \varepsilon_0,\varepsilon_0+\delta,\ldots,
 \varepsilon_0+N\delta.
\]

For each such set, put \(g_n=g_{\varepsilon_0+n\delta}\).
In column \(n\) we place \(g_n\) states, one above the other.
To indicate whether there is a state in row \(k\) of this column,
we put, for \(k=1,\ldots,\max_n g_n\),
\[
 b_{n,k}=
 \begin{cases}
 1,&g_n\ge k,\\
 0,&g_n<k.
 \end{cases}
\]
Counting the states in column \(n\) and the pairs of neighboring
states in columns \(n\) and \(n+1\), respectively, gives
\begin{equation}
 g_n=\sum_kb_{n,k},\qquad
 \min\{g_n,g_{n+1}\}=\sum_kb_{n,k}b_{n+1,k}.
 \label{eq:S-layers}
\end{equation}
A maximal sequence of consecutive states in a given row forms
one ladder \(I\). A gap in the row separates two ladders, even
if the corresponding columns are occupied in a lower row. If
the first state of \(I\) is in column \(q\) and the ladder has
length \(|I|=L\), its unnormalized Gibbs weight is
\begin{equation}
 W_I=e^{-\beta(\varepsilon_0+q\delta)}
 \frac{1-r^L}{1-r}.
 \label{eq:S-run-weight}
\end{equation}

\begin{lemma}[Decomposition of the bath into ladders]
Let \(\mathcal R\) denote the set of all ladders obtained in this
way. Then
\begin{align}
 Z_B&=\sum_{I\in\mathcal R}W_I,
 \label{eq:S-Z-runs}\\
 Z_BA_B(\delta)&=
 \sum_{I\in\mathcal R}W_Ia_{|I|}(r),
 \label{eq:S-A-runs}\\
 \sum_{I\in\mathcal R}|I|&=D.
 \label{eq:S-length-runs}
\end{align}
\end{lemma}

\begin{proof}
Each energy eigenvector of the bath belongs to precisely one
ladder. Summing the Gibbs weights of the ladders thus gives
\(Z_B\), while summing their lengths gives \(D\).

By the second identity in Eq.~\eqref{eq:S-layers}, each state of
a ladder contributes to the numerator of \(A_B(\delta)\) if it has
a neighbor to its right. Thus only the last state is omitted.
The contribution of a ladder of length \(L\) starting in column
\(q\) is therefore
\[
 e^{-\beta(\varepsilon_0+q\delta)}
 \sum_{\ell=0}^{L-2}r^\ell
 =
 e^{-\beta(\varepsilon_0+q\delta)}
 \frac{1-r^{L-1}}{1-r}
 =
 W_Ia_L(r).
\]
Summing over \(I\) gives Eq.~\eqref{eq:S-A-runs}.
\end{proof}

It remains to see how the probability changes when we add one
more level to a ladder.

\begin{lemma}
For \(0<r<1\),
\begin{equation}
 a_{L+1}(r)-a_L(r)=
 \frac{r^{L-1}(1-r)^2}
 {(1-r^{L+1})(1-r^L)}>0.
 \label{eq:S-a-monotone}
\end{equation}
\end{lemma}

\begin{proof}
From the expression for \(a_L(r)\) we get
\begin{align*}
 a_{L+1}-a_L
 &=
 \frac{(1-r^L)^2-(1-r^{L-1})(1-r^{L+1})}
 {(1-r^{L+1})(1-r^L)}\\
 &=
 \frac{r^{L-1}(1-r)^2}
 {(1-r^{L+1})(1-r^L)}.
\end{align*}
This is positive since \(0<r<1\).
\end{proof}

\begin{theorem}[Unique optimal bath at fixed dimension]
For every \(D\)-dimensional finite bath,
\begin{equation}
 A_B(\delta)\le\frac{1-r^{D-1}}{1-r^D}.
 \label{eq:S-D-upper}
\end{equation}
Equality holds if and only if, up to an additive constant, the bath has the
nondegenerate spectrum
\[
 0,\delta,\ldots,(D-1)\delta.
\]
\end{theorem}

\begin{proof}
Equations~\eqref{eq:S-Z-runs} and \eqref{eq:S-A-runs} give
\[
 A_B(\delta)=
 \frac{\sum_IW_Ia_{|I|}(r)}{\sum_IW_I}.
\]
Since each ladder has at most \(D\) levels and \(a_L(r)\)
increases with \(L\), this average is at most \(a_D(r)\). Moreover,
every ladder has a nonzero Gibbs weight. Thus equality requires
each of them to have length \(D\). By Eq.~\eqref{eq:S-length-runs}
there can be only one such ladder. Conversely, for a single ladder
of \(D\) levels we clearly obtain \(a_D(r)\). Its lowest energy
is immaterial as adding a constant to \(H_B\) changes neither
the Gibbs state nor the set of energy-conserving unitaries.
\end{proof}

\paragraph{Relation to previous results.}
For a two-level system our expression for \(A_B(\delta)\) gives the
maximum probability of a transition from the excited state to the
ground state. We discuss how this relates to the bounds obtained
previously and then consider the transfer of a coherence.

\emph{The role of the highest energy level of the bath.}
Let \(\varepsilon_{\max}\) be the highest energy of the bath and put
\[
 p_{\rm top}=
 \frac{g_{\varepsilon_{\max}}e^{-\beta\varepsilon_{\max}}}{Z_B},
 \qquad
 R_B(\delta)=\frac1{Z_B}
 \sum_{\varepsilon<\varepsilon_{\max}}e^{-\beta\varepsilon}
 [g_\varepsilon-g_{\varepsilon+\delta}]_+.
\]
Separating the contribution of the highest energy level in
Eq.~\eqref{eq:deficit-main} we get
\[
 A_B(\delta)=1-p_{\rm top}-R_B(\delta).
\]
For a qubit of energy gap \(\delta\), the quantity \(\alpha\) of
Ref.~\cite{ScharlauMueller2018} is the probability of exciting the
qubit. Hence, by Eq.~\eqref{eq:notes-directional-q},
\[
 \alpha_{\max}=rA_B(\delta)
 =r[1-p_{\rm top}-R_B(\delta)]
 \le r(1-p_{\rm top}).
\]
The inequality is the bound in Eq.~(10) of Ref.~\cite{ScharlauMueller2018}.
From our expression for \(R_B(\delta)\) we see that equality
holds precisely when \(g_\varepsilon\leq g_{\varepsilon+\delta}\)
at every bath energy below \(\varepsilon_{\max}\).
Notice the direction of this inequality. For instance, let
the bath have energies \(0\) and \(\delta\) with degeneracies
\(2\) and \(1\), respectively. Only one of the two ground
states can be taken to the excited state of the bath during
the downward transition of the system. Consequently
\(\alpha_{\max}=r/(2+r)\), whereas \(r(1-p_{\rm top})=2r/(2+r)\).

For a nondegenerate ladder we have equality.
The probability of excitation \(ra_D(r)\) then agrees with
Eq.~(9) of Ref.~\cite{ScharlauMueller2018}, while the probability
of de-excitation \(a_D(r)\) agrees with Theorem~3, Eq.~(49), in
the preprint version of Ref.~\cite{BiswasDatta2024}, with their
oscillator cutoff \(d=D-1\).

\emph{Degenerate energy levels of the bath.}
Suppose the bath energies are \(\varepsilon_j=\varepsilon_0+j\delta\),
\(j=0,\ldots,N\), with degeneracies \(g_j\). Using the representation
in Appendix~D, Lemma~12 of Ref.~\cite{VomEnde2022}, one can write
the probability of de-excitation as
\[
 \lambda_{\rm pop}
 =\frac{\sum_{j=0}^{N-1}r^j\Tr(B_{j+1}B_{j+1}^\dagger)}
        {\sum_{j=0}^{N}g_jr^j}.
\]
Here \(B_{j+1}\) is a \(g_{j+1}\)-by-\(g_j\) block of an
energy-preserving unitary. It is a contraction, so
\[\Tr(B_{j+1}B_{j+1}^\dagger)\le\min\{g_j,g_{j+1}\}.\]
By interchanging the states in neighboring columns as in
Fig.~\ref{fig:transport}(b), we can saturate these inequalities
simultaneously for all \(j\). What is important for our purposes
is that we can use the same pairs of bath states for all the
transitions in the superposition.

\emph{Transfer of a coherence.}
A resonant harmonic oscillator can realize a \(\beta\)-swap of
a two-level system~\cite{AlhambraCooling2019}. In the simultaneous
\(\beta\)-swap of Hu and Ding~\cite{HuDing2019} both downward
transitions raise the oscillator by one quantum. In particular,
if the oscillator starts in \(\ket n\), their unitary takes
\((a\ket{s_1}+b\ket{s_2})\ket n\) into
\((a\ket{t_1}+b\ket{t_2})\ket{n+1}\) for every \(n\).
For a finite bath there are always initial states in which it
cannot absorb \(\delta\). In Eq.~\eqref{eq:notes-signed-unitary}
we leave these components unchanged. The question then is how
small we can make their total Gibbs probability by choosing
the spectrum of the bath (Theorem~\ref{thm:cap}).

\begin{remark}[Infinite and zero temperature]
At infinite temperature, \(a_D(1)=1-1/D\). Each ladder now has
weight proportional to its length \(L\). Since \(1-1/L\) is still
strictly increasing, the same proof gives the unique optimal
spectrum. To achieve an error of at most \(0<\eta<1\) we need a
bath of dimension at least \(\lceil1/\eta\rceil\).

At zero temperature only the ground state subspace of the bath
is occupied and the optimal spectrum need no longer be unique.
Even a single qubit of gap \(\delta\) in its ground state allows
for a transfer with probability one.
\end{remark}

\section{A restriction on the energy range of the bath}
\label{sec:S-bandwidth}

The energy range of the optimal bath of dimension \(D\) found in
Sec.~\ref{sec:optimalD} is \((D-1)\delta\). Let us now see what
happens if the available range is smaller. As before we take
\(0<\beta<\infty\), \(\delta>0\), \(r=e^{-\beta\delta}\) and
\(D=\dim\mathcal H_B\). Let
\[
 W_B=\varepsilon_{\max}-\varepsilon_{\min}
\]
be the spectral bandwidth. We use
\[
 S_L(r)=\sum_{n=0}^{L-1}r^n=\frac{1-r^L}{1-r},\qquad
 a_L(r)=\frac{S_{L-1}(r)}{S_L(r)},\qquad S_0(r)=0.
\]
For a ladder \(I\) of length \(L_I\) with lowest energy \(e_I\),
we have \(W_I=e^{-\beta e_I}S_{L_I}(r)\). Thus by
Sec.~\ref{sec:optimalD},
\begin{equation}
 D=\sum_I L_I,\qquad Z_B=\sum_IW_I,\qquad
 A_B(\delta)=\frac{\sum_IW_Ia_{L_I}(r)}{\sum_IW_I}.
 \label{eq:S-bandwidth-run-identities}
\end{equation}
The restriction on the bandwidth now enters in two ways. It limits
the length of each ladder, and for a given length it also limits
how high we can place its lowest energy level.

\begin{theorem}[Maximum length of a ladder and probability of transfer]
\label{thm:S-bandwidth}
Set
\[
 K_B=\min\!\left\{D,\;1+\left\lfloor\frac{W_B}{\delta}\right\rfloor\right\}.
\]
Then
\begin{equation}
 A_B(\delta)\leq a_{K_B}(r)
 =\frac{1-r^{K_B-1}}{1-r^{K_B}}.
 \label{eq:S-bandwidth-bound}
\end{equation}
Equality holds if and only if all the ladders in the decomposition
of Sec.~\ref{sec:optimalD} have length \(K_B\).
\end{theorem}

\begin{proof}
The difference between the highest and lowest energies of ladder
\(I\) is \((L_I-1)\delta\le W_B\). Since also \(L_I\le D\),
we have \(L_I\le K_B\). Recall from Eq.~\eqref{eq:S-a-monotone}
that
\[
 a_{L+1}(r)-a_L(r)
 =\frac{r^{L-1}(1-r)^2}{(1-r^{L+1})(1-r^L)}>0.
\]
The probability in Eq.~\eqref{eq:S-bandwidth-run-identities} is
thus an average of numbers bounded by \(a_{K_B}\). The bound is
saturated precisely when every ladder has length \(K_B\), since
none of the Gibbs weights vanishes.
\end{proof}

\begin{corollary}[When can the bound be saturated?]
\label{cor:S-bandwidth-cap}
For a bath of dimension \(D\) and bandwidth \(W_B\le W\), put
\(K=\min\{D,1+\lfloor W/\delta\rfloor\}\). Then \(A_B(\delta)\le
a_K(r)\). There exists such a bath saturating the bound if and
only if \(K\) divides \(D\).
\end{corollary}

\begin{proof}
As above, all the ladders must have length \(K\) for equality
to hold. As their lengths add up to \(D\), we must have \(D=qK\)
for some positive integer \(q\). Conversely, we can take the \(K\)
energies \(0,\delta,\ldots,(K-1)\delta\), each with degeneracy \(q\).
This gives \(q\) ladders of length \(K\) and the bandwidth is
\((K-1)\delta\le W\). For \(K=1\) the bound is zero and every
admissible bath saturates it.
\end{proof}

\subsection{The case in which \texorpdfstring{\(K\)}{K} does not divide \texorpdfstring{\(D\)}{D}}
\label{sec:exactD}

A dependence on the parity of the reservoir dimension was
found by Allahverdyan \emph{et al.}~\cite{Allahverdyan2011} in
optimizing the cooling of an initially thermal two-level system
by an externally driven unitary. There the optimal reservoir
can have just two distinct energies. In our case the maximum probability for a
bath of dimension at most \(D\) can be attained in dimension
exactly \(D\) if and only if \(K\) divides \(D\). For \(K=2\)
this gives an even--odd effect. In repeated cooling cycles, the largest energy gap of
the machine bounds the cooling attainable~\cite{Clivaz2019}.
Here it bounds the number of rungs of a ladder of spacing
\(\delta\).

Suppose now that \(D=mK+s\), where \(0<s<K\). The preceding
corollary tells us that at least one ladder has to be shorter than
\(K\). Should we choose one ladder of length \(s\), or can we do
better by shortening several ladders? We will show that one shorter
ladder suffices and determine where to place it.

We take the ground state energy to be zero. Consider ladders of
lengths \(1\le l_i\le K\) with \(\sum_i l_i=D\), whose lowest
energies are \(0\le e_i\le W-(l_i-1)\delta\). If we allow each
bath state to be paired only within its own ladder, we get the
probability
\begin{equation}
 T=\frac{\sum_i e^{-\beta e_i}S_{l_i-1}}
          {\sum_i e^{-\beta e_i}S_{l_i}} .
 \label{eq:ratio}
\end{equation}
By Eq.~\eqref{eq:S-bandwidth-run-identities}, for every bath we
can choose the ladders so that \(T=A_B(\delta)\). Conversely, given
any such choice of ladders, we can take their direct sum as the
bath. There may now be additional pairs of states differing in energy
by \(\delta\). These can only increase the probability, since
\(\min(\sum_i a_i,\sum_i b_i)\ge\sum_i\min(a_i,b_i)\), while the
partition function is unchanged. The two maxima are therefore equal.
The maximum of \(T\) exists since there are finitely many partitions
of \(D\) and the allowed initial energies for each partition form
a compact set.

Denote the maximum by \(t\). We have \(t>0\) since \(K\ge2\), and
\(t<a_K\) by Corollary~\ref{cor:S-bandwidth-cap}. It is convenient
to subtract \(t\) times the denominator in Eq.~\eqref{eq:ratio}
from the numerator. The resulting difference is at most zero, with
equality precisely for an optimal choice of ladders. For fixed
lengths we may now vary the initial energies independently. We get
\begin{equation}
 0=\max_{\sum_i l_i=D}\sum_i f(l_i),\qquad
 f(l)=\max_{0\le e\le W-(l-1)\delta} e^{-\beta e}(S_{l-1}-tS_l).
 \label{eq:score}
\end{equation}
For each length \(l\) the maximum over \(e\) is attained at one
of the two ends of the allowed interval. Putting
\(a=1-t>0,\ b=1-rt>0,\ w=e^{-\beta W}\le r^{K-1}\), we have
\begin{equation}
 f(l)=\max\{G(l),B(l)\},\qquad
 G(l)=\frac{a-br^{l-1}}{1-r},\quad
 B(l)=\frac{w(ar^{1-l}-b)}{1-r}.
 \label{eq:ends}
\end{equation}
Indeed, \(S_{l-1}-tS_l=S_l(a_l-t)\). If the probability for a
ladder exceeds \(t\), we should give it as much Gibbs weight as
possible, i.e., put its lowest level at zero. This gives \(G(l)\).
If \(a_l<t\), we should put its highest level at \(W\), which gives
\(B(l)\). For \(a_l=t\) both expressions vanish. Both \(G\) and \(B\)
are strictly increasing and \(B\) is strictly convex.

Since the sum in Eq.~\eqref{eq:score} vanishes at the maximum,
at least one of its terms is nonpositive. Suppose there were two
such terms, with lengths \(u\) and \(v\). If \(u+v\le K\) we could
replace the two ladders by a single one, since
\(f(u+v)>f(u)\ge f(u)+f(v)\). If \(u+v>K\), we could replace them
by ladders of lengths \(K\) and \(u+v-K\). Indeed, \(u,v<K\) since
\(f(K)>0\), and strict convexity gives
\[
 f(K)+f(u+v-K)\ \ge\ B(K)+B(u+v-K)
 \ >\ B(u)+B(v)=f(u)+f(v).
\]
Thus there is precisely one ladder, say of length \(u\), for which
\(f(u)\le0\).

It remains to show that all the other ladders have length \(K\).
Suppose one of them has length \(l<K\). Adding a level to this
ladder increases its contribution by \(G(l+1)-G(l)=br^{l-1}\).
We take this level from the ladder of length \(u\). If \(u=1\),
we have simply removed a nonpositive term. If \(u\ge2\), the loss is
\[
 B(u)-B(u-1)=wa r^{1-u}\le wb\le br^{K-1}<br^{l-1},
\]
where \(a\le br^{u-1}\) follows from \(f(u)\le0\).
In either case we have increased the sum, contrary to our assumption.
Hence there are \(m\) ladders of length \(K\) starting at zero and
one of length \(s\) ending at \(W\). Substituting these energies
and lengths in Eq.~\eqref{eq:ratio} gives Eq.~\eqref{eq:cap}.
Notice that \(W\) need not be an integer multiple of \(\delta\).

\begin{corollary}[Minimum dimension and energy range of the bath]
\label{cor:S-joint-resources}
For a target error $0<\eta<1$, define
\begin{equation}
 L_{\min}(\eta)=\left\lceil
 \frac{\log\!\left(1+\frac{e^{\beta\delta}-1}{\eta}\right)}
 {\beta\delta}\right\rceil.
 \label{eq:S-Lmin-resources}
\end{equation}
If the probability of failure is to be at most \(\eta\), or if
we require the normalized diamond distance from the ideal operation
to be at most \(\eta\), then
\begin{equation}
 D\geq L_{\min}(\eta),\qquad
 W_B\geq [L_{\min}(\eta)-1]\delta.
 \label{eq:S-resource-lower-bounds}
\end{equation}
Both lower bounds are attained simultaneously by the nondegenerate
ladder of length $L_{\min}(\eta)$.
\end{corollary}

\begin{proof}
By Theorem~\ref{thm:fixed} of the Letter and Corollary~\ref{cor:notes-diamond} the minimum error in both
cases is \(1-A_B(\delta)\). Thus Theorem~\ref{thm:S-bandwidth} gives
\[
 \eta\geq1-A_B(\delta)\geq 1-a_{K_B}(r)
 =\frac{(1-r)r^{K_B-1}}{1-r^{K_B}}
 =\frac{e^{\beta\delta}-1}{e^{K_B\beta\delta}-1}.
\]
Solving for \(K_B\) we get
\[
 e^{K_B\beta\delta}\geq
 1+\frac{e^{\beta\delta}-1}{\eta},
 \qquad K_B\geq
 \frac{\log\!\left(1+\frac{e^{\beta\delta}-1}{\eta}\right)}
 {\beta\delta}.
\]
Since \(K_B\) is an integer we have \(K_B\ge L_{\min}(\eta)\),
which gives Eq.~\eqref{eq:S-resource-lower-bounds}. Conversely,
a single ladder of length \(L_{\min}\) has dimension \(L_{\min}\),
bandwidth \((L_{\min}-1)\delta\) and probability of failure
\((e^{\beta\delta}-1)/(e^{L_{\min}\beta\delta}-1)\le\eta\).
\end{proof}

If only upper bounds on the dimension and bandwidth are specified,
the two inequalities in Eq.~\eqref{eq:S-resource-lower-bounds} are
also sufficient, since we can use the ladder just constructed.
When the dimension is prescribed, however, the extra states have
nonzero Gibbs probabilities and we must use Eq.~\eqref{eq:cap}.

In particular, the exact minimum bandwidth is
\begin{equation}
 W_{\min}(\eta)=[L_{\min}(\eta)-1]\delta.
 \label{eq:S-Wmin}
\end{equation}
To see how rapidly the required energy range grows, put
\[
 Q(\eta)=\frac1\beta
 \log\!\left(1+\frac{e^{\beta\delta}-1}{\eta}\right).
\]
The elementary inequality $y-1\leq\lceil y\rceil-1<y$ gives
\begin{equation}
 Q(\eta)-\delta\leq W_{\min}(\eta)<Q(\eta).
 \label{eq:S-Wmin-rounding}
\end{equation}
At fixed $\beta$ and $\delta$, this proves
\[
 W_{\min}(\eta)=\frac1\beta\log\frac1\eta+O(1)
 \quad (\eta\downarrow0).
\]
The term of order one includes the effect of rounding the length
of the ladder to an integer.

\subsection{Mean energy of the optimal ladder}

We measure the energies of the bath from its ground state.
We are interested in its mean energy \emph{before} the interaction.
The heat dissipated in cooling by a sequence of interactions with
thermal machines is a different quantity~\cite{Taranto2025}.
For a nondegenerate ladder of \(L\) levels the mean energy is
\begin{equation}
 \overline E_L
 =\delta\frac{\sum_{n=0}^{L-1}nr^n}{S_L(r)}
 =\delta\left[\frac{r}{1-r}-\frac{Lr^L}{1-r^L}\right].
 \label{eq:S-ladder-mean-energy}
\end{equation}
Indeed, $\sum_{n=0}^{L-1}nr^n=r\,dS_L/dr$. Differentiating
$\log S_L=\log(1-r^L)-\log(1-r)$ gives the last expression.
Since $0<r<1$, $Lr^L\to0$ and $1-r^L\to1$. Therefore
\begin{equation}
 0\leq\overline E_L<\frac{\delta r}{1-r},\qquad
 \lim_{L\to\infty}\overline E_L
 =\frac{\delta}{e^{\beta\delta}-1}.
 \label{eq:S-bounded-mean}
\end{equation}
Thus, by increasing the length of the ladder we can make the
error arbitrarily small and keep the mean energy below
\(\delta/(e^{\beta\delta}-1)\). Could we do better by choosing
a different spectrum?

\subsection{Least mean energy for a given accuracy}
\label{sec:mean}
To answer this question let us write \(x=\beta\delta\) and
\(c_\beta=\delta/(e^x-1)\). For an arbitrary bath, averaging
over the ladders as in Eq.~\eqref{eq:runs} and using
Eq.~\eqref{eq:S-ladder-mean-energy}, we obtain
\begin{equation}
 \eta_B=\sum_I\pi_I\eta_{L_I},\quad
 \overline E_B=\sum_I\pi_I(e_I+\overline E_{L_I}),\quad
 \overline E_L=c_\beta(1-L\eta_L).
 \label{eq:run-E}
\end{equation}
Set \(a=e^x-1\) and define
\[
 f(y)=\frac{y}{x}\log(1+a/y),\quad
 f''(y)=-\frac{a^2}{xy(y+a)^2}<0,\qquad 0<y\le1.
\]
Notice that \(f(\eta_L)=L\eta_L\). Since \(e_I\ge0\), we have
\(\overline E_B\ge c_\beta[1-\sum_I\pi_I f(\eta_{L_I})]\).
By concavity of \(f\) this gives Eq.~\eqref{eq:mean}. As \(y\)
tends to zero, \(f(y)\) tends to zero as well. Hence no smaller
upper bound on the mean energy than \(c_\beta\) would allow us
to make the error arbitrarily small.

For a prescribed error \(\eta\) we can say more. Let \(J\) be the
function obtained by joining the successive points
\((\eta_L,\overline E_L)\) and \((\eta_{L+1},\overline E_{L+1})\)
by straight lines. Since the points lie on the convex decreasing
function \(c_\beta[1-f(y)]\), \(J\) is also convex and decreasing.
Thus Eq.~\eqref{eq:run-E} and Jensen's inequality give
\(\overline E_B\ge\sum_I\pi_I J(\eta_{L_I})\ge J(\eta_B)\ge J(\eta)\)
whenever \(\eta_B\le\eta\).

Suppose \(\eta_{L+1}<\eta<\eta_L\). Take \(u\) copies of the ladder
of length \(L\) and \(v\) copies of the ladder of length \(L+1\),
all starting at zero. The first \(L\) levels then have degeneracy
\(u+v\) and the last one has degeneracy \(v\). The probability
of being in one of the shorter ladders is
\(uS_L/(uS_L+vS_{L+1})\). By varying the integers \(u,v\) we can
make this probability approach
\((\eta-\eta_{L+1})/(\eta_L-\eta_{L+1})\) from below. The error
then stays below \(\eta\), while the mean energy approaches
\(J(\eta)\). At the endpoints one ladder suffices. For intermediate
errors the required ratio \(u/v\) need not be rational, which is why
we give the infimum of the mean energy.

\section{A bath of noninteracting thermal qubits}
\label{sec:QB-notes}
Let us now take \(N\) qubits, each of energy gap \(\delta\), as
our heat bath. For \(0<r=e^{-\beta\delta}<1\) and \(N\ge1\) we have
\begin{equation}
 H_B=\delta\sum_{i=1}^{N}|1\rangle\langle1|_i,
 \qquad D_N=2^N,\qquad W_N=N\delta.
 \label{eq:QB-H}
\end{equation}
To obtain the energy \(n\delta\) we have to excite \(n\) of
the \(N\) qubits. Thus the degeneracy of this energy is
\(\binom Nn\) and the partition function is \((1+r)^N\).
By Theorem~\ref{thm:fixed} we obtain
\begin{equation}
 A_N^{\rm qb}(r)=\frac{P_N(r)}{(1+r)^N},\qquad
 P_N(r)=\sum_{n=0}^{N}c_{N,n}r^n,
 \quad c_{N,n}=\min\left\{\binom Nn,\binom N{n+1}\right\}.
 \label{eq:QB-A}
\end{equation}
We put \(\binom Nn=0\) for \(n<0\) or \(n>N\), so that
\(c_{N,N}=0\). As before, \(\eta_N^{\rm qb}=1-A_N^{\rm qb}\)
is both the minimum probability of failure and the minimum
normalized diamond distance. Although the qubits do not interact
in Eq.~\eqref{eq:QB-H}, the unitary in Eq.~\eqref{eq:TO} can act
on all of them simultaneously.

One should distinguish restricting the number of bath qubits
with which the system can interact at a time~\cite{HuScarani2025}
from restricting an operation to two energy levels of the
\emph{system}~\cite{LostaglioETO2018,HackMendl2025}. For the latter
restriction, allowing auxiliary systems in Gibbs states as
catalysts can change which transformations are possible~\cite{SonNg2024}. In our case
any memory has to be taken from the \(N\) qubits themselves.
The advantage of retaining part of a machine between successive
interactions has also been studied in cooling~\cite{TarantoMemory2020}.

In Fig.~\ref{fig:performance}(a) we see that the error is the same
for one and two qubits, for three and four qubits, and so on.
The following proposition gives the decrease in the error each
time a further qubit is of use.

\begin{proposition}[Adding one qubit to the bath]
Let \(C_j=(j+1)^{-1}\binom{2j}{j}\) be the \(j\)th Catalan number,
with \(C_0=1\). For every \(m\ge1\),
\begin{align}
 A_{2m}^{\rm qb}&=A_{2m-1}^{\rm qb},
 \label{eq:QB-parity}\\
 A_{2m+1}^{\rm qb}-A_{2m}^{\rm qb}
 &=\frac{C_m r^m}{(1+r)^{2m+1}}>0.
 \label{eq:QB-improvement}
\end{align}
Equivalently, if $m=\lceil N/2\rceil$ and $q=r/(1+r)^2$, then
\begin{equation}
 A_N^{\rm qb}=
 \frac{1}{1+r}\sum_{j=0}^{m-1}C_j q^j.
 \label{eq:QB-catalan}
\end{equation}
\end{proposition}

\begin{proof}
To see which of the two degeneracies is smaller, notice that for
\(0\le n<N\),
\[
 \frac{\binom N{n+1}}{\binom Nn}=\frac{N-n}{n+1}.
\]
It is at least one precisely when $n\leq(N-1)/2$.
Consequently
\[
 c_{2m,n}=\begin{cases}
 \binom{2m}{n},&n\leq m-1,\\
 \binom{2m}{n+1},&n\geq m,
 \end{cases}
\quad
 c_{2m-1,n}=\begin{cases}
 \binom{2m-1}{n},&n\leq m-1,\\
 \binom{2m-1}{n+1},&n\geq m.
 \end{cases}
\]
For \(N=2m-1\) the two central degeneracies are equal. Using
Pascal's identity we get
\begin{equation}
 c_{2m,n}=c_{2m-1,n}+c_{2m-1,n-1}
 \quad\hbox{for every integer }n.
 \label{eq:QB-coeff-parity}
\end{equation}
Indeed, for \(n\le m-1\) we use the first expression for both
terms on the right, and for \(n\ge m+1\) we use the second.
For \(n=m\) we get
\(\binom{2m-1}{m+1}+\binom{2m-1}{m-1}=\binom{2m}{m+1}\),
since \(\binom{2m-1}{m-1}=\binom{2m-1}{m}\).
Multiplying Eq.~\eqref{eq:QB-coeff-parity} by \(r^n\) and summing
over \(n\) gives \(P_{2m}=(1+r)P_{2m-1}\). The partition function
has increased by precisely the same factor. Thus the probability
of transfer remains unchanged.

For \(2m+1\) qubits there is an additional contribution,
\begin{equation}
 c_{2m+1,n}=c_{2m,n}+c_{2m,n-1}+C_m\,\mathbf1_{\{n=m\}}.
 \label{eq:QB-coeff-increase}
\end{equation}
Again we can apply Pascal's identity directly except for \(n=m\).
Here we need \(\binom{2m+1}{m}=\binom{2m}{m}+\binom{2m}{m-1}\),
whereas \(c_{2m,m}+c_{2m,m-1}=2\binom{2m}{m-1}\). The difference is
\[
 \binom{2m}{m}-\binom{2m}{m-1}
 =\binom{2m}{m}\left(1-\frac{m}{m+1}\right)=C_m.
\]
Hence \(P_{2m+1}=(1+r)P_{2m}+C_mr^m\). Dividing by the partition
function we obtain Eq.~\eqref{eq:QB-improvement}. Starting with
\(A_1^{\rm qb}=1/(1+r)\) and adding the successive increases in
the probability we arrive at Eq.~\eqref{eq:QB-catalan}.
\end{proof}

For example,
\begin{align}
 A_1^{\rm qb}=A_2^{\rm qb}&=\frac{1}{1+r},\\
 A_3^{\rm qb}=A_4^{\rm qb}&=\frac{1+3r+r^2}{(1+r)^3},\\
 A_5^{\rm qb}=A_6^{\rm qb}&=\frac{1+5r+10r^2+5r^3+r^4}{(1+r)^5}.
\end{align}
Thus even though each additional qubit doubles the dimension and
increases the energy range by \(\delta\), it helps only if the
number of qubits we already have is even. Let us now estimate how
many qubits we need to make the probability of failure small.

\begin{proposition}[Probability of failure for a bath of qubits]
Put
\[
 \rho=\frac{2\sqrt r}{1+r}\in(0,1),\qquad q=\frac{r}{(1+r)^2}.
\]
For every $N\geq1$,
\begin{equation}
 0<\eta_N^{\rm qb}\leq\rho^N.
 \label{eq:QB-chernoff}
\end{equation}
More precisely, for \(m=\lceil N/2\rceil\) we have
\begin{align}
 \eta_N^{\rm qb}
 &=\frac{1}{1+r}\sum_{j=m}^{\infty}C_jq^j,
 \label{eq:QB-tail}\\
 \frac{C_mq^m}{1+r}
 &\leq\eta_N^{\rm qb}
 \leq\frac{C_mq^m}{(1+r)(1-4q)}.
 \label{eq:QB-finite-tail-bounds}
\end{align}
In particular,
\begin{equation}
 \lim_{N\to\infty}\frac{1}{N}\log\eta_N^{\rm qb}
 =\log\rho<0.
 \label{eq:QB-rate}
\end{equation}
\end{proposition}

\begin{proof}
For the interchanges used in Theorem~\ref{thm:fixed} the transfer
can fail only if at least half the bath qubits are excited. Indeed,
from Eq.~\eqref{eq:deficit-main} we have
\[
 \eta_N^{\rm qb}
 =\frac{1}{(1+r)^N}
 \sum_{n=\lceil N/2\rceil}^{N}
 \left[\binom Nn-\binom N{n+1}\right]r^n.
\]
The term with \(n=N\) is strictly positive. Let \(K\) be the
number of excited qubits in the bath. Each qubit is excited with
probability \(p=r/(1+r)\), independently of the others, so
\(\Pr(K=n)=\binom Nn r^n/(1+r)^N\). Omitting the second
binomial coefficient gives
\[
 \eta_N^{\rm qb}\leq\Pr(K\geq\lceil N/2\rceil)
 \leq\Pr(K\geq N/2).
\]
On the event \(K\ge N/2\) we have \(e^{tK}\ge e^{tN/2}\)
for \(t>0\). Thus
\[
 \Pr(K\geq N/2)
 \leq e^{-tN/2}\mathbb E(e^{tK})
 =e^{-tN/2}(1-p+pe^t)^N.
\]
Choose $t=\log(1/r)>0$.  Then $e^{-tN/2}=r^{N/2}$ and
$1-p+pe^t=2/(1+r)$, yielding Eq.~\eqref{eq:QB-chernoff}.

Since \(\rho<1\), it follows that \(A_N^{\rm qb}\to1\).
Letting \(N\) tend to infinity in Eq.~\eqref{eq:QB-catalan}
and subtracting the first \(m\) terms gives Eq.~\eqref{eq:QB-tail}.
Keeping just the first term of the remaining sum gives the lower
bound in Eq.~\eqref{eq:QB-finite-tail-bounds}. To obtain the upper
bound, notice that the ratio of successive Catalan numbers is
\[
 \frac{C_{j+1}}{C_j}
 =\frac{(2j+2)(2j+1)}{(j+2)(j+1)}
 =4-\frac{6}{j+2}<4.
\]
Hence \(C_{m+k}q^{m+k}\le C_mq^m(4q)^k\) for \(k\ge0\).
Summing the geometric series and using \(4q=\rho^2<1\) gives the
upper bound in Eq.~\eqref{eq:QB-finite-tail-bounds}.

To determine how fast the error goes to zero, we use the fact that
\(\binom{2m}{m}\) is the largest of the \(2m+1\) binomial
coefficients whose sum is \(4^m\). Hence
\[
 \frac{4^m}{2m+1}\leq\binom{2m}{m}\leq4^m.
\]
Consequently
\[
 \frac{(4q)^m}{(1+r)(m+1)(2m+1)}
 \leq\eta_N^{\rm qb}
 \leq\frac{(4q)^m}{(1+r)(m+1)(1-4q)}.
\]
Taking logarithms, dividing by $N$, and using $m/N\to1/2$ and
$\log N/N\to0$ proves Eq.~\eqref{eq:QB-rate}.
\end{proof}

\paragraph{Comparison with dynamic cooling.}
The exponent \(\log\cosh(\beta\delta/2)\) appears already in
the cooling of a two-level system by a reservoir of spins
[see Eqs.~(75) and (76) of the preprint of
Ref.~\cite{Allahverdyan2011}]. There one minimizes the excited
state population of an initially thermal system by allowing an
external source of work. Here we maximize the probability of
transferring an arbitrary state by an energy-conserving unitary.
The distinction is apparent even for the transfer of a single
population. If \(n\) bath qubits are excited, we can use at most
\(\binom N{n+1}\) final bath states. This restriction is absent
when one sorts populations by an arbitrary permutation.
An even--odd effect occurs also in the latter problem, where
one counts the total number of qubits, including the qubit to be
cooled~\cite{Lin2024,Bassman2024}.

\paragraph{Comparison with a nondegenerate ladder.}
The \(N\) qubits have \(2^N\) states but only \(N+1\) different
energies. For a bath with the same energies and no degeneracies
we have
\[
 a_{N+1}(r)=\frac{1-r^N}{1-r^{N+1}},\qquad
 \eta_{N+1}^{\rm ladder}
 =\frac{(1-r)r^N}{1-r^{N+1}}.
\]
For \(N=1\) the two baths coincide. For \(N\ge2\) the ground
state and the state of energy \(N\delta\) are nondegenerate,
whereas the energy \(\delta\) has degeneracy \(N\).
There is therefore one ladder of length \(N+1\) and at least
one shorter ladder. By Theorem~\ref{thm:S-bandwidth} we have
\(A_N^{\rm qb}<a_{N+1}(r)\).

The comparison in Fig.~\ref{fig:performance}(a) is thus for a
fixed energy range \(N\delta\). If we fixed only the dimension
\(2^N\), the optimal ladder would have energy range
\((2^N-1)\delta\). For fixed \(0<r<1\) the limits of \(N^{-1}\log\eta\)
for the two baths in the figure are \(\log r\) for the ladder
and \(\log\rho\) for the qubits. Since
\(\rho/r=2/[\sqrt r(1+r)]>1\), the error decreases faster for
the ladder.

At infinite temperature (\(r=1\)) the differences of successive
degeneracies in the expression for \(\eta_N^{\rm qb}\) cancel
except for the central term, leaving
\[
 \eta_{2m}^{\rm qb}(1)=\eta_{2m-1}^{\rm qb}(1)
 =\frac{1}{4^m}\binom{2m}{m}.
\]
\paragraph{Dependence on temperature.}
For a fixed \(x=\beta\delta>0\) we have
\(\rho=2\sqrt r/(1+r)=1/\cosh(x/2)\). Thus Eq.~\eqref{eq:QB-rate}
gives Eq.~\eqref{eq:qubit-rate} of the Letter. Expanding the rate
at high temperatures we obtain
\(\log\cosh(x/2)=x^2/8+O(x^4)\). Here we have first taken
\(N\to\infty\) at a fixed temperature and only then considered
small \(x\).

\subsection{A random walk and a thermal process with memory}
\label{sec:walk}

We can understand why adding a qubit helps only every second
time by giving Eq.~\eqref{eq:QB-catalan} a simple interpretation.
Consider a random walk starting at zero, with independent steps
\(+1\) and \(-1\) of probabilities \(p_+=1/(1+r)\) and
\(p_-=r/(1+r)\), respectively. Let \(T\) be the first time
the walk reaches \(+1\). If \(T=2j+1\), the walk must return to
zero after \(2j\) steps without having visited \(+1\), and then
take one step to the right. Of the \(\binom{2j}{j}\) paths returning
to zero, \(\binom{2j}{j-1}\) visit \(+1\), as can be seen by
reflecting the path after its first visit to \(+1\). This leaves
\(C_j\) paths and hence
\[
 \Pr(T=2j+1)=C_j p_+^{j+1}p_-^{j}.
\]
Summing and using Eq.~\eqref{eq:QB-catalan} yields
\(A_N^{\rm qb}=\Pr(T\le N)\).

Let us calculate the probability of failure in a different way.
A walk which has failed to reach \(+1\) in \(2m-1\) steps must
have made at least \(m\) steps to the left. Conversely, if it has
remained nonpositive up to the \(m\)th step to the left, it can
no longer reach \(+1\) by time \(2m-1\). Let \(j\le m-1\) be
the number of steps to the right before the \(m\)th step to the
left. By the same reflection
argument the number of allowed paths before this last step to the
left is \(\binom{m+j-1}{j}-\binom{m+j-1}{j-1}
=\frac{m-j}{m}\binom{m+j-1}{j}\). Thus
\begin{equation}
 \eta_{2m}^{\rm qb}=\eta_{2m-1}^{\rm qb}
 =p_-^m\sum_{j=0}^{m-1}\frac{m-j}{m}
 \binom{m+j-1}{j}p_+^j .
 \label{eq:memory-id}
\end{equation}
The right-hand side is precisely the coefficient \(\mathbb E\)
in the first line of Eq.~(C21) of Ref.~\cite{Czartowski2023}.
To see this, set their memory dimension to \(m\),
\(\Gamma_{12}=p_+\), \(\Gamma_{21}=p_-\) and \(i=j+1\).
In that work one approximates a \(\beta\)-swap by means of a
memory and Markovian thermal processes~\cite{LostaglioKorzekwa2022,Czartowski2023}.
For an initially excited qubit the two probabilities of failure
coincide [Eqs.~(C19a) and (C20) of Ref.~\cite{Czartowski2023}].
We can thus also recover the exponent in Eq.~\eqref{eq:qubit-rate}
from their Eq.~(C23), since \(4p_+p_-=1/\cosh^2(x/2)\) and
\(m/N\to1/2\). The agreement for this input does not imply
that the two sets of channels coincide.

\section{Transfer of a single off-diagonal element}\label{sec:pairs}

What happens if the initial and final subspaces have a state in
common? In this case we can still ask how much of \(\rho_{ab}\)
can contribute to the final matrix element \(\rho'_{cd}\).
For example, consider shifting the coherence between the two
upper levels of an equally spaced three-level system to the
two lower ones~\cite{LostaglioPRX2015}. Using an infinite ladder,
one can attain a coefficient of one for the downward shift
and \(e^{-\beta\delta}\) for the reverse shift. We now determine
both coefficients for an arbitrary finite bath.
Let \(a\ne b\) and \(c\ne d\) label vectors in an orthonormal
energy eigenbasis. The two pairs may share a level. We assume
\begin{equation}
 E_a-E_b=E_c-E_d,\qquad
 E_a-E_c=E_b-E_d=\delta>0.
 \label{eq:S-pairs}
\end{equation}
Define
\[
 T_{ab\to cd}(\cE)
 :=
 \bra{c}\cE(\ketbra{a}{b})\ket{d}.
\]

\begin{theorem}[Optimal transfer of a coherence]
For every thermal operation implemented with the prescribed bath,
\begin{equation}
 |T_{ab\to cd}(\cE)|\le A_B(\delta).
 \label{eq:S-pair-upper}
\end{equation}
There exists an energy-preserving unitary for which
\begin{equation}
 T_{ab\to cd}(\cE)=A_B(\delta),\qquad
 p_{c|a}=p_{d|b}=A_B(\delta).
 \label{eq:S-pair-achieve}
\end{equation}
For the reverse task,
\begin{equation}
 \sup_{\cE}|T_{cd\to ab}(\cE)|
 =e^{-\beta\delta}A_B(\delta).
 \label{eq:S-pair-reverse}
\end{equation}
\end{theorem}

\begin{proof}
Combining Eqs.~\eqref{eq:S-endpoint} and \eqref{eq:S-population}
we get
\[
 |T_{ab\to cd}(\cE)|
 \le\sqrt{p_{c|a}p_{d|b}}
 \le A_B(\delta).
\]

To see that we can attain equality, let
\(m_\varepsilon=\min\{g_\varepsilon,g_{\varepsilon+\delta}\}\)
and choose subspaces
\[
 S_\varepsilon\subseteq\Pi_\varepsilon\cH_B,\qquad
 T_{\varepsilon+\delta}\subseteq\Pi_{\varepsilon+\delta}\cH_B
\]
of dimension \(m_\varepsilon\). Thus
\[
 S_\varepsilon=\Pi_\varepsilon\cH_B
 \quad\text{if }g_\varepsilon\le g_{\varepsilon+\delta},
\]
and
\[
 T_{\varepsilon+\delta}=\Pi_{\varepsilon+\delta}\cH_B
 \quad\text{if }g_\varepsilon>g_{\varepsilon+\delta}.
\]
Let \(W_\varepsilon\) be a unitary map from \(S_\varepsilon\)
onto \(T_{\varepsilon+\delta}\). We use the same \(W_\varepsilon\)
for both transitions and require that
\begin{equation}
 \ket{a,\psi}\longmapsto\ket{c,W_\varepsilon\psi},
 \qquad
 \ket{b,\psi}\longmapsto\ket{d,W_\varepsilon\psi},
 \quad \psi\in S_\varepsilon.
 \label{eq:S-pair-map}
\end{equation}
Let \(\psi\) run over an orthonormal basis of \(S_\varepsilon\)
for each \(\varepsilon\). The vectors on each side of
Eq.~\eqref{eq:S-pair-map} form an orthonormal set, even when the
initial and final pairs have a level in common. Corresponding
vectors have the same total energy, so we can complete the
transformation to a unitary in each subspace of given total energy.

This completion cannot give any additional contribution to the
transitions \(a\to c\) and \(b\to d\). Indeed, if
\(g_\varepsilon\le g_{\varepsilon+\delta}\), we have already
specified the action of the unitary on all initial bath states
of energy \(\varepsilon\) for both \(a\) and \(b\). Otherwise,
we have used all final bath states of energy \(\varepsilon+\delta\)
for both \(c\) and \(d\), and any remaining input orthogonal to
the specified subspace has to be mapped orthogonally to these
outputs.

For each bath vector used in Eq.~\eqref{eq:S-pair-map} the final
state of the bath is the same for both transitions. Consequently,
\[
 T_{ab\to cd}(\cE)
 =
 \frac1{Z_B}\sum_\varepsilon
 e^{-\beta\varepsilon}m_\varepsilon
 =A_B(\delta),
\]
and the same calculation gives
\(p_{c|a}=p_{d|b}=A_B(\delta)\).

For the reverse transitions the bath starts with energy
\(\varepsilon+\delta\). Using \(W_\varepsilon^\dagger\) we obtain
\[
 \frac1{Z_B}\sum_\varepsilon
 e^{-\beta(\varepsilon+\delta)}m_\varepsilon
 =
 e^{-\beta\delta}A_B(\delta).
\]
That this is also an upper bound follows from Eq.~\eqref{eq:S-endpoint}
and Lemma~\ref{lem:notes-signed-population}.
\end{proof}

\section{A thermal qubit with the same energy gap}\label{sec:pair-qubit}

Let us see explicitly how to transfer a coherence by means of a
single thermal qubit \(A\). For \(D=2\) the optimal bath is a
qubit of energy gap \(\delta\). Taking its ground state energy
to be zero, we have
\[
 H_A=\delta\ketbra{1}{1},\qquad
 \tau_A=q_0\ketbra{0}{0}+q_1\ketbra{1}{1},
 \qquad
 \frac{q_1}{q_0}=e^{-\beta\delta}.
\]
For the two transitions in Eq.~\eqref{eq:S-pairs} we can choose
the following energy-conserving unitary
\begin{align}
 U\ket{a,0}
 &=
 \cos\theta\,\ket{a,0}
 +e^{i\phi}\sin\theta\,\ket{c,1},
 \nonumber\\
 U\ket{c,1}
 &=
 -e^{-i\phi}\sin\theta\,\ket{a,0}
 +\cos\theta\,\ket{c,1},
 \nonumber\\
 U\ket{b,0}
 &=
 \cos\theta\,\ket{b,0}
 +e^{i\phi}\sin\theta\,\ket{d,1},
 \nonumber\\
 U\ket{d,1}
 &=
 -e^{-i\phi}\sin\theta\,\ket{b,0}
 +\cos\theta\,\ket{d,1}.
 \label{eq:S-qubit-U}
\end{align}
We leave all remaining vectors unchanged. For \(\theta=\pi/2\) we obtain
\[
 \bra{c}\cE(\ketbra{a}{b})\ket{d}=q_0=\frac{1}{1+e^{-\beta\delta}},
 \qquad
 \bra{a}\cE(\ketbra{c}{d})\ket{b}=q_1=\frac{e^{-\beta\delta}}{1+e^{-\beta\delta}} .
\]
In both downward transitions the qubit goes from \(\ket0\) to \(\ket1\).
Consider, for instance, an equally spaced three-level system and take
\((a,b,c,d)=(2,1,1,0)\). We interchange \(\ket{2,0}\) with
\(\ket{1,1}\) and \(\ket{1,0}\) with \(\ket{0,1}\), up to phases.
This gives the maximum contribution \(q_0\rho_{21}\) to \(\rho'_{10}\).
Since the two pairs have \(\ket1\) in common, Theorem~\ref{thm:fixed}
does not apply to the transfer of the whole state in this example.

\section{Changing the spectrum of the bath}

Changing the system Hamiltonian can change the set of thermal
operations discontinuously~\cite{VomEnde2022}. Let us keep
\(H_S\) fixed and vary only the Hamiltonian of the bath.
Since we require exact energy conservation, an arbitrarily
small change in the level spacings of the bath can prevent
it from absorbing \(\delta\). Consider, for instance, the optimal
nondegenerate ladder.
\begin{corollary}[Arbitrarily small detuning can remove exact transport]
Let \(H_0=\sum_{n=0}^{D-1}n\delta\ketbra{n}{n}\).
For every \(\kappa>0\) we can choose a \(D\)-dimensional Hamiltonian
\(H_\kappa\) such that
\(\|H_\kappa-H_0\|<\kappa\) and \(A_{B_\kappa}(\delta)=0\).
\end{corollary}

\begin{proof}
For \(D=1\) take \(H_\kappa=H_0\). For \(D\ge2\) choose
\(0<\alpha<\kappa/(D-1)^2\) and put
\[
 H_\kappa=\sum_{n=0}^{D-1}(n\delta+\alpha n^2)\ketbra{n}{n}.
\]
Then \(\|H_\kappa-H_0\|=\alpha(D-1)^2<\kappa\). For \(m>n\) we have
\(E_m-E_n=(m-n)\delta+\alpha(m^2-n^2)>\delta\). Hence no two
energies differ by \(\delta\), and every term in
Eq.~\eqref{eq:signed-q} vanishes.
\end{proof}

In Fig.~\ref{fig:performance}(b) we saw that by increasing the
dimension of the bath we may reduce the maximum probability of
transfer. There we added energy eigenstates to the bath. If
instead we append an independent system in a Gibbs state, we can
always choose to leave this system untouched.

\begin{proposition}[Appending an independent thermal bath]
If $C$ is a further Gibbs bath at the same temperature, then
$A_{B\otimes C}(\delta)\ge A_B(\delta)$.
\end{proposition}
\begin{proof}
Let \(U\) be optimal for \(B\). Since the joint Gibbs state is
\(\tau_B\otimes\tau_C\), we obtain the same channel by applying
\(U\otimes\id_C\) and tracing out both baths. This unitary conserves
the total energy of the system and the two baths.
\end{proof}

\section{How accurately do we have to conserve energy?}
\label{dt:norm}

Suppose we allow a small change in the energy of the system and
bath. We keep the initial state of the bath equal to the Gibbs
state of its actual Hamiltonian. For comparison, one can also
fix an operation conserving the energy of the unperturbed system
and then perturb the Hamiltonian~\cite{Saha2024}. Here we optimize
over all unitaries satisfying
\begin{equation}
 \|[H_{SB},U]\|_\infty
 =\|U^\dagger H_{SB}U-H_{SB}\|_\infty
 =\max_{\rho_{SB}}\big|\Tr[H_{SB}(U\rho_{SB}U^\dagger-\rho_{SB})]\big|
 \le\varepsilon .
 \label{dt:budget}
\end{equation}
The second equality follows by taking an eigenvector of the
difference of the two operators corresponding to the largest
eigenvalue in absolute value. A related relaxation, with a different
normalization, was proposed in Ref.~\cite{VomEnde2022}. We use an
absolute error in units of energy, independent of the choice of
the zero of energy.

What does Eq.~\eqref{dt:budget} tell us about the change of energy
in a single run? If the initial state is an eigenvector \(\ket i\)
of \(H_{SB}\) of energy \(\mathcal E_i\), the second moment of the
change of energy is
\begin{equation}
 \sum_k(\mathcal E_k-\mathcal E_i)^2|\bra kU\ket i|^2
 =\|[H_{SB},U]\ket i\|^2\le\varepsilon^2 .
 \label{dt:second}
\end{equation}
Thus a change \(L>\varepsilon\) is possible with probability as
large as \(\varepsilon^2/L^2\), as one can see by rotating two
levels separated by \(L\). In Sec.~\ref{dt:window} we bound the
change of energy in every run.

The operations of Eq.~\eqref{dt:budget} need not preserve the
Gibbs state. We can, however, bound how far we take the system
from equilibrium in one application.

\begin{proposition}\label{dt:equilibrium}
If \(\gamma_S=e^{-\beta H_S}/Z_S\) and
\(\cE_U(X)=\Tr_B[U(X\otimes\tau_B)U^\dagger]\), then
\begin{equation}
 \tfrac12\|\cE_U(\gamma_S)-\gamma_S\|_1
 \le\tanh(\beta\varepsilon/2).
 \label{dt:gibbs}
\end{equation}
\end{proposition}
\begin{proof}
Put \(\rho=\gamma_S\otimes\tau_B\), \(\sigma=U\rho U^\dagger\)
and \(d=\|\rho-\sigma\|_1/2\). For natural logarithms we obtain
\[
 D(\rho\|\sigma)+D(\sigma\|\rho)
 =\Tr[(\rho-\sigma)(\log\rho-\log\sigma)]\le 2d\beta\varepsilon,
\]
since \(\|\log\rho-\log\sigma\|_\infty=\beta\|[H_{SB},U]\|_\infty\).
For \(d>0\), measure the projection onto the positive eigenspace
of \(\rho-\sigma\). The probabilities of this outcome are \(x+d\)
and \(x\), respectively. By monotonicity of relative entropy
the same sum is at least
\[
 d\log\frac{(x+d)(1-x)}{x(1-x-d)}
 =d\log\left(1+\frac{d}{x(1-x-d)}\right)
 \ge 2d\log\frac{1+d}{1-d},
\]
where the minimum occurs at \(x=(1-d)/2\). This gives
\(d\le\tanh(\beta\varepsilon/2)\). The partial trace can only
decrease the distance. Interchanging the two levels of a qubit
of gap \(\varepsilon\) saturates the bound.
\end{proof}

\subsection{The same bath operator for all the transitions}

Denote by \(\lambda_\varepsilon\) the largest probability of
exact transfer on finding the system in the final subspace,
subject to Eq.~\eqref{dt:budget}. Let \(\ket n\), \(0\le n\le N\),
be an orthonormal energy eigenbasis of the bath, \(D=N+1\),
with energies \(b_n\) listed with multiplicity and Gibbs weights
\(p_n=e^{-\beta b_n}/Z_B\). As before,
\(\Delta_j=E_{s_j}-E_{t_j}\).

\begin{lemma}\label{dt:commonlemma}
The condition \(P_T\cE_U(X)P_T=\lambda VXV^\dagger\) for all
\(X=P_SXP_S\) is equivalent to
\begin{equation}
 (P_T\otimes\id)U(P_S\otimes\id)=V\otimes W,\qquad
 \lambda=\sum_n p_n\|W\ket n\|^2
 \label{dt:common}
\end{equation}
for a contraction \(W\) acting on the bath. Here \(W\)
is the operator \(C\) in Eq.~\eqref{eq:common-EM} of the End Matter.
\end{lemma}
\begin{proof}
The Kraus operators of the projected map on the initial subspace
are \(\sqrt{p_n}\,P_T\bra m U\ket n P_S\), where the matrix element
is taken on the bath. The Choi matrix of the desired map is a
multiple of the projector onto the vectorization of \(V\).
Each Kraus operator must therefore be proportional to \(V\),
since the corresponding rank-one terms in the Choi matrix are
positive. As \(p_n>0\) for all \(n\), we have
\(P_T\bra m U\ket nP_S=W_{mn}V\), also for \(\lambda=0\).
Unitarity gives \(W^\dagger W\le\id\). Substituting these
operators into the projected map proves the converse.
\end{proof}

Taking the matrix element of the commutator between \(\ket{s_j}\)
and \(\ket{t_j}\) gives
\begin{equation}
 C_j=[H_B,W]-\Delta_jW,\qquad
 (C_j)_{mn}=(b_m-b_n-\Delta_j)W_{mn},\qquad
 \|C_j\|_\infty\le\varepsilon .
 \label{dt:compressed}
\end{equation}
In particular the sum of the squared moduli in any row or
column of \(C_j\) is at most \(\varepsilon^2\).

Let us pair some of the initial bath vectors \(\ket n\) with
distinct final vectors \(\ket{m(n)}\). For each pair put
\[
 d_n=\max_j|b_{m(n)}-b_n-\Delta_j|,\qquad
 r_\varepsilon(x)=
 \begin{cases}
  1& x=0,\\
  \min\{1,\varepsilon/x\}&x>0 .
 \end{cases}
\]
Rotate \(\ket{s_j,n}\) and \(\ket{t_j,m(n)}\) by an angle with
sine \(r_\varepsilon(d_n)\), the same for all \(j\) at fixed
\(n\), and leave the remaining vectors unchanged. The pairs are
orthogonal even when a final bath vector is used as an initial
one in another pair. On each pair the norm of the commutator
is \(|b_{m(n)}-b_n-\Delta_j|r_\varepsilon(d_n)\). Hence
\begin{equation}
 \lambda_\varepsilon\ge
 \sum_{n\ {\rm paired}}p_n r_\varepsilon(d_n)^2 .
 \label{dt:lower}
\end{equation}

One can also take a reflection in each pair with off-diagonal
entries \(r_\varepsilon(d_n)\) and opposite diagonal entries of
modulus \(\sqrt{1-r_\varepsilon(d_n)^2}\). Then \(U^2=\id\).
Putting \(K=(U^\dagger H_{SB}U-H_{SB})/2\) gives
\([H_{SB}+K,U]=0\) and \(\|K\|_\infty\le\varepsilon/2\).
This construction conserves the energy of a Hamiltonian including
an interaction. The bath is still initially in the Gibbs state
of \(H_B\).

\subsection{Bounds for an arbitrary bath}

Write \(\Delta_{\max}=c+h\) and \(\Delta_{\min}=c-h\), where
\(h\ge0\). We have
\begin{equation}
 q_B(c)r_\varepsilon(h)^2\le\lambda_\varepsilon
 \le r_\varepsilon(h)^2 .
 \label{dt:spread}
\end{equation}
Indeed, subtracting Eq.~\eqref{dt:compressed} for the two extreme
energy changes gives \(2h\|W\|_\infty\le 2\varepsilon\).
For the lower bound pair as many bath vectors as possible at
energies \(b\) and \(b+c\) and use Eq.~\eqref{dt:lower}.
For \(c>0\) a ladder of spacing \(c\) gives \(q_B(c)\to1\)
as its length increases, so the upper bound is the supremum
over all finite baths. For \(c=0\) take \(m(n)=n\).

If the energy differences are equal, one can solve the
optimization for any nonresonant bath at sufficiently small
\(\varepsilon\).
\begin{proposition}\label{dt:assignprop}
Let \(\Delta_j=\delta\) for every \(j\),
\(d_{mn}=|b_m-b_n-\delta|>0\) for all \(m,n\) and
\(0\le\varepsilon\le\min_{mn}d_{mn}\). Then
\begin{equation}
 \lambda_\varepsilon=\varepsilon^2
 \max_{\pi}\sum_n\frac{p_n}{d_{\pi(n),n}^2},
 \label{dt:assign}
\end{equation}
where the maximum is over permutations of the bath eigenvectors.
\end{proposition}
\begin{proof}
For \(\varepsilon>0\), let \(X_{mn}=|(C_j)_{mn}|^2/\varepsilon^2\).
The row and column sums are at most one. We can add nonnegative
entries to make them equal to one, since the total row and column
deficits coincide. This can only increase
\(\varepsilon^2\sum_{mn}p_n X_{mn}/d_{mn}^2\), whose initial
value is \(\lambda\). By the Birkhoff--von Neumann theorem the
resulting matrix is a convex combination of permutations. The
best permutation therefore gives an upper bound which is attained
by Eq.~\eqref{dt:lower}. If \(\varepsilon=0\), Eq.~\eqref{dt:compressed}
gives \(W=0\).
\end{proof}

\section{A slightly perturbed ladder}
\label{dt:ladder}

Let \(b_0<\cdots<b_N\), \(N\ge1\), and \(\Delta_j>0\). Suppose
each transition of the system is nearly resonant with the
transition of the bath from \(\ket n\) to \(\ket{n+1}\). Put
\begin{equation}
 d_n=\max_j|b_{n+1}-b_n-\Delta_j|\quad (n<N),\qquad
 L=b_N-b_0+\Delta_{\max},\qquad
 \Gamma=\min_{j,m,n:\,m\ne n+1}|b_m-b_n-\Delta_j| .
 \label{dt:separation}
\end{equation}
The minimum includes all final bath levels when \(n=N\).

\begin{theorem}\label{dt:thmladder}
If \(\Gamma>0\), \(\max_{n<N}d_n\le\Gamma/2\) and
\(0\le\varepsilon\le\Gamma^2/(4L)\), then
\begin{equation}
 \lambda_\varepsilon=\sum_{n<N}p_n r_\varepsilon(d_n)^2
                  +p_N\frac{\varepsilon^2}{L^2}.
 \label{dt:opt}
\end{equation}
\end{theorem}

Why does the last term contain \(L\)? When the bath starts in
its highest level we could simply leave its energy unchanged
and induce the system transition with a small probability. But
the final bath vector would then be the same as for the transition
from \(\ket{N-1}\) to \(\ket N\). We show that it is optimal
to use the lowest level as the final one in this case.

\begin{proof}
Pair \(n\mapsto n+1\) for \(n<N\) and \(N\mapsto0\).
Equation~\eqref{dt:lower} gives the right-hand side of
Eq.~\eqref{dt:opt}. To prove optimality take \(W\) in
Eq.~\eqref{dt:common} for an optimal unitary. Let \(w_n=W\ket n\),
\(v=w_N\), \(z=|v_0|\) and \(u=\varepsilon/\Gamma\le1/4\).
The last inequality follows from \(\Gamma\le L\).
For \(n<N\), use the column \(n\) of Eq.~\eqref{dt:compressed}
with a label attaining \(d_n\). Since all other entries in this
column have mismatch at least \(\Gamma\), we have
\(d_n^2\|w_n\|^2\le\varepsilon^2\).
Together with \(\|W\|_\infty\le1\) this gives
\[
 a_n=r_\varepsilon(d_n)^2-\|w_n\|^2\ge0.
\]
Use the label attaining \(\Delta_{\max}\) for column \(N\)
and row zero. Their common entry has modulus \(Lz\), whence
\begin{equation}
 z\le\frac{\varepsilon}{L},\qquad \|v\|\le u,\qquad
 \max\left\{\sum_{m>0}|v_m|^2,\sum_{n<N}|W_{0n}|^2\right\}
 \le R^2:=\frac{\varepsilon^2-L^2z^2}{\Gamma^2}.
 \label{dt:tail}
\end{equation}

Divide the columns \(n<N\) into the sets
\(S=\{n:d_n\le\varepsilon\}\) and \(I=\{n:d_n>\varepsilon\}\).
For \(J=S,I\), let \(J'=\{n+1:n\in J\}\) and
\(D_J=\sum_{n\in J}a_n\). Comparing with the operation which
uses only the pairs \(n\mapsto n+1\) gives
\[
 p_N(D_S+D_I)\le\sum_{n<N}p_na_n\le p_N\|v\|^2,
\]
where the first inequality follows from \(p_n\ge p_N\).
In particular \(D_S+D_I\le u^2\). It suffices to show
\begin{equation}
 \|v\|^2\le D_S+D_I+(\varepsilon/L)^2 .
 \label{dt:goal}
\end{equation}

For \(n\in I\) put \(O_n=\sum_{m\ne n+1}|W_{mn}|^2\).
The column bound for the label attaining \(d_n\) gives
\[
 d_n^2|W_{n+1,n}|^2+\Gamma^2O_n\le\varepsilon^2,
 \qquad
 (\Gamma^2-d_n^2)O_n\le d_n^2a_n .
\]
Thus \(O_n\le a_n/3\). Using the same label for row \(n+1\)
we obtain
\[
 \Gamma^2\sum_{k\ne n}|W_{n+1,k}|^2
 \le\varepsilon^2-d_n^2|W_{n+1,n}|^2
 =d_n^2(a_n+O_n)\le\Gamma^2a_n/3 .
\]
Let \(B\) be the matrix formed by the columns in \(S\) and
denote restrictions to rows by subscripts. Summing over \(I\)
gives \(\|v_{I'}\|^2+\|B_{I'}\|_F^2\le D_I/3\), where
\(\|\cdot\|_F\) denotes the Frobenius norm. Since
\(B^\dagger B\le\id\) and \(\Tr(\id-B^\dagger B)=D_S\),
\[
 B_{S'}^\dagger B_{S'}=B^\dagger B-B_0^\dagger B_0-B_{I'}^\dagger B_{I'}
 \succeq(1-D_S-R^2-D_I/3)\id\succeq(1-2u^2)\id .
\]

Let \(P\) project onto the range of \(B\). Taking the trace of
\(BB^\dagger+vv^\dagger\le\id\) against \(P\) gives
\(\|Pv\|^2\le |S|-\Tr B^\dagger B=D_S\).
For a unit vector \(y\) perpendicular to this range we have
\(B_{S'}^\dagger y_{S'}=-B_0^\dagger y_0-B_{I'}^\dagger y_{I'}\).
The square matrix \(B_{S'}\) has smallest singular value at
least \(\sqrt{1-2u^2}\ge1/2\) if \(S\ne\varnothing\).
Thus, also for empty \(S\),
\[
 \|y_{S'}\|\le2\big(R|y_0|+\sqrt{D_I/3}\|y_{I'}\|\big).
\]
Using Eq.~\eqref{dt:tail} we obtain
\begin{align*}
 |y^\dagger v|
 &\le z|y_0|+R\|y_{S'}\|+\sqrt{D_I/3}\|y_{I'}\|\\
 &\le (z+2R^2)|y_0|+(1+2R)\sqrt{D_I/3}\|y_{I'}\|.
\end{align*}
Maximizing over \(y\) and applying Cauchy--Schwarz gives
\[
 \|(\id-P)v\|^2\le(z+2R^2)^2+(1+2R)^2D_I/3
 \le(\varepsilon/L)^2+D_I .
\]
Indeed \(R\le1/4\), and the derivative of
\(z+2(\varepsilon^2-L^2z^2)/\Gamma^2\) on
\([0,\varepsilon/L]\) is at least \(1-4L\varepsilon/\Gamma^2\ge0\).
Adding the bound on \(\|Pv\|^2\) proves Eq.~\eqref{dt:goal}.
\end{proof}

\subsection{The order of the limits}

Let us return to the example of Sec.~SX,
\(b_n=n\delta+\alpha n^2\), \(\alpha>0\), with all
\(\Delta_j=\delta>0\). Then
\(d_n=(2n+1)\alpha\), \(\Gamma=\delta\) and
\(L=(N+1)\delta+\alpha N^2\). Denoting the Gibbs weights of
the perturbed bath by \(p_n(\alpha)\), we obtain
\begin{equation}
 \lambda_\varepsilon(\alpha)=
 \sum_{n<N}p_n(\alpha)\min\left\{1,
 \frac{\varepsilon^2}{(2n+1)^2\alpha^2}\right\}
 +p_N(\alpha)\frac{\varepsilon^2}{[(N+1)\delta+\alpha N^2]^2}
 \label{dt:quadratic}
\end{equation}
if \((2N-1)\alpha\le\delta/2\) and
\(\varepsilon\le\delta^2/(4L)\).
For fixed \(N\) and \(y\ge0\) these conditions hold at
\(\varepsilon=y\alpha\) for sufficiently small \(\alpha\). Thus
\begin{equation}
 \lim_{\alpha\downarrow0}\lambda_{y\alpha}(\alpha)=
 \sum_{n<N}p_n(0)\min\left\{1,\frac{y^2}{(2n+1)^2}\right\}.
 \label{dt:limit}
\end{equation}
If \(\varepsilon\) tends to zero first, exact energy conservation
precludes the transfer. If \(\alpha\) tends to zero first at
fixed sufficiently small \(\varepsilon>0\), all the forward
transitions have unit probability conditional on the corresponding
initial bath level. Taking \(\varepsilon\) to zero then removes
the last term in Eq.~\eqref{dt:quadratic}. Hence
\[
 \lim_{\alpha\downarrow0}\lim_{\varepsilon\downarrow0}
 \lambda_\varepsilon(\alpha)=0,\qquad
 \lim_{\varepsilon\downarrow0}\lim_{\alpha\downarrow0}
 \lambda_\varepsilon(\alpha)=1-p_N(0).
\]

\section{Bounding the change of energy in every run}
\label{dt:window}

Let us now require \(\bra{k}U\ket i=0\) whenever
\(|\mathcal E_k-\mathcal E_i|>w\), for the joint energy
eigenvectors of Eq.~\eqref{dt:second}, with \(w\ge0\).
Equivalently, on any test input two measurements of the joint
energy, before and after the operation, could give only differences
in \([-w,w]\). We do not make these measurements on the unknown
state. For a discussion of finite energy shells and of the
resolution with which heat is measured see
Refs.~\cite{Aberg2014,Potts2021}.

\begin{theorem}\label{dt:matchthm}
Take two copies of the bath eigenbasis and join the initial
vector \(n\) to the final vector \(m\) if
\begin{equation}
 \Delta_{\max}-w\le b_m-b_n\le\Delta_{\min}+w .
 \label{dt:edges}
\end{equation}
The optimal probability of exact transfer is
\begin{equation}
 \lambda^{\rm win}_w=\max_{\mathcal M}
 \sum_{(n,m)\in\mathcal M}p_n ,
 \label{dt:matching}
\end{equation}
where the maximum is over matchings, i.e., sets of pairs which
use each initial and each final vector at most once.
\end{theorem}
\begin{proof}
By Eq.~\eqref{dt:common}, \(W_{mn}\ne0\) requires
\(|b_m-b_n-\Delta_j|\le w\) for all \(j\), giving
Eq.~\eqref{dt:edges}. The matrix \(X_{mn}=|W_{mn}|^2\) has row
and column sums at most one. Complete \(X\) to a doubly stochastic
matrix by taking \(X^{\mathsf T}\) as the lower right block
and diagonal matrices of the row and column deficits as the
upper right and lower left blocks, respectively. Restricting
a Birkhoff--von Neumann decomposition to the upper left block
gives a convex combination of partial permutation matrices on
the allowed edges. Linearity gives the desired upper bound.
Interchanging \(\ket{s_j,n}\) and \(\ket{t_j,m}\) on the chosen
pairs for all \(j\) attains it, since the reverse changes also
lie in \([-w,w]\).
\end{proof}

For \(\Delta_{\max}-\Delta_{\min}>2w\) there are no edges.
In the quadratic example with \(w<\delta\), only \(n\mapsto n+1\)
with \((2n+1)\alpha\le w\) contribute. Their Gibbs weights add.
More generally, for any spectrum and \(w>0\),
\begin{equation}
 \lambda^{\rm win}_\varepsilon\le\lambda_\varepsilon\le
 \min\{1,\lambda^{\rm win}_w+k(\varepsilon/w)^2\},
 \qquad k=\begin{cases}1&\Delta_{\min}=\Delta_{\max},\\
                         2&\Delta_{\min}<\Delta_{\max}.
          \end{cases}
 \label{dt:comparison}
\end{equation}
The interchanges of the preceding proof at \(w=\varepsilon\)
satisfy Eq.~\eqref{dt:budget}. Conversely, for an optimal \(W\)
under Eq.~\eqref{dt:budget}, retain only the entries of
\(|W_{mn}|^2\) on allowed edges for \(w\). The same decomposition
bounds their weighted sum by \(\lambda^{\rm win}_w\). For the
remaining entries at least one of the extreme values of
\(\Delta_j\) violates the window. For each extreme value,
Eq.~\eqref{dt:compressed} bounds the sum of those squared moduli
in each column by \((\varepsilon/w)^2\). Summing these bounds
and averaging with \(p_n\) proves Eq.~\eqref{dt:comparison}.

\subsection{Choosing the bath}

Put \(a=\Delta_{\max}-w\), \(b=\Delta_{\min}+w\). If the interval
\([a,b]\) contains zero, \(m(n)=n\) gives unit probability.
Suppose \(0<a\le b\). For a bath of dimension at most \(D\) and
energy range at most \(W_0\), let \(K=\min\{D,1+\lfloor W_0/a\rfloor\}\).
Then
\begin{equation}
 \max_B\lambda^{\rm win}_w=
 1-\left[\sum_{i=0}^{K-1}
 \exp\big(\beta\min\{ib,W_0-(K-1-i)a\}\big)\right]^{-1}.
 \label{dt:bestwindow}
\end{equation}
Indeed, identifying the two copies of each eigenvector gives a
collection of disjoint increasing paths, possibly with isolated
vertices. The probability of failure is a Gibbs-weighted average
of the probabilities of being at the top of each path. On a
path of length \(\ell\) let \(x_i\) be the energy difference
between its top and the level \(i\) steps below it. The failure
probability on this path is \(1/\sum_{i=0}^{\ell-1}e^{\beta x_i}\).
One has \(\ell\le K\) and
\(x_i\le\min\{ib,W_0-(\ell-1-i)a\}\). Equality holds simultaneously
for a suitable path, since the right-hand side starts at zero
and has successive differences in \([a,b]\). Increasing \(\ell\)
by one when feasible gives a new upper bound at \(i+1\) at least
as large as the old one at \(i\), and adds a term at \(i=0\).
A single path of length \(K\) therefore suffices.

If the dimension is exactly \(D\), one can still reduce the
problem to finitely many choices. Place the bath in \([0,W_0]\)
and partition \(D\) into path lengths \(\ell\le K\).
At fixed top \(t\in[(\ell-1)a,W_0]\) take the energies counted
from the bottom to be \(e_i=\max\{ia,t-(\ell-1-i)b\}\),
\(0\le i<\ell\). These are the smallest allowed values and are
jointly attainable. They maximize the partition function at fixed
top weights. The ratio of the sum of the top weights to the
partition function is, with all other tops fixed, linear-fractional
in \(e^{-\beta t}\) between successive breakpoints. Its minimum
is attained at an endpoint or a breakpoint
\(t=ia+(\ell-1-i)b\) in range. Choosing such a value for each
path and minimizing over partitions gives the optimal failure
probability. Coincident energies on different paths are allowed.

\section{An exchange interaction of finite duration}
\label{dt:pulse}

How much of the coherence can be transferred if the interaction
in Sec.~SIII is applied off resonance? For a fixed pairing
\(n\mapsto m(n)\ne n\), let \(\mathcal A\) be the set of paired
initial bath vectors. Apply the Hamiltonian \(H_{SB}+K\) for
a time \(t\), where
\begin{equation}
 K=g\sum_{n\in\mathcal A}\sum_j
 \big(\ketbra{t_j,m(n)}{s_j,n}+\ketbra{s_j,n}{t_j,m(n)}\big),
 \qquad g>0.
 \label{dt:interaction}
\end{equation}
We take \(\hbar=1\) and assume we can address the indicated pairs.
For \(U=\exp[-it(H_{SB}+K)]\), we have
\([H_{SB},U]=-[K,U]\), so \(2g=2\|K\|_\infty\) is an upper
bound on \(\|[H_{SB},U]\|_\infty\). Switching the interaction on
and off can require work~\cite{Shu2019,Guarnieri2020}.

Put \(\omega_n=b_{m(n)}-b_n\), \(\nu_{jn}=\Delta_j-\omega_n\)
and \(\Omega_{jn}=\sqrt{g^2+\nu_{jn}^2/4}\).
Subtracting the mean energy on a pair leaves
\(g\sigma_x+\nu_{jn}\sigma_z/2\) in the ordered basis
\((\ket{s_j,n},\ket{t_j,m(n)})\). Its square is
\(\Omega_{jn}^2\id\). For a pulse centered at time \(\tau\), the
unitary in the interaction picture is
\(U_\tau=e^{iH_{SB}(\tau+t/2)}Ue^{-iH_{SB}(\tau-t/2)}\).
Exponentiating the two-dimensional blocks gives
\begin{equation}
 \bra{t_j,m(n)}U_\tau\ket{s_j,n}
  =-i e^{-i\nu_{jn}\tau}f_{jn}(t),\qquad
 f_{jn}(t)=\frac{g}{\Omega_{jn}}\sin(\Omega_{jn}t).
 \label{dt:rabi}
\end{equation}
Thus the commutator norm is \(\max_{1\le j\le M,\,n\in\mathcal A}|\nu_{jn}f_{jn}(t)|\),
where the maximum is over all system labels and paired bath vectors.

\subsection{Equal energy changes}

For \(\Delta_j=\delta\) all amplitudes in Eq.~\eqref{dt:rabi}
are independent of \(j\) at fixed \(n\). Hence for every \(t\)
we transfer the state exactly on success, with probability
\[
 \lambda(t)=\sum_{n\in\mathcal A}p_nf_n(t)^2 .
\]
The mean change of bare energy is
\(\sum_{n\in\mathcal A}p_n(\omega_n-\delta)f_n(t)^2\) for every
initial state of the source. In particular for
\(b_n=n(\delta+\alpha)\) and \(m(n)=n+1\), \(n<N\), it is
\(\alpha\lambda(t)\). The first maximum occurs at
\(t=\pi/\sqrt{4g^2+\alpha^2}\) and equals
\begin{equation}
 \max_t\lambda(t)=(1-p_N)\frac{4g^2}{4g^2+\alpha^2}.
 \label{dt:peak}
\end{equation}
Here \(p_N\) is evaluated for the detuned ladder. This expression
is the envelope obtained by optimizing the duration at each
detuning. At fixed duration one must retain the sine in
Eq.~\eqref{dt:rabi}.

Suppose we know only that \(|\delta-\omega_n|\le d\). Let
\(Q=\sum_{n\in\mathcal A}p_n>0\). One duration suffices to ensure
\begin{equation}
 t_*=\frac{\pi}{\sqrt{4g^2+d^2}},\qquad
 \frac{\lambda(t_*)}{Q}\ge\frac{4g^2}{4g^2+d^2}.
 \label{dt:robust}
\end{equation}
Indeed, writing \(\Omega_*=\sqrt{g^2+d^2/4}\), use
\(\sin(\pi x/2)\ge x\) for \(0\le x\le1\) at
\(x=\Omega_n/\Omega_*\). Each \(f_n(t_*)\) is then at least
\(g/\Omega_*\). If the allowed spectra include one for which
every \(|\delta-\omega_n|=d\), the envelope in that case gives
the same upper bound on the worst-case ratio for any duration.
This proves optimality among rectangular pulses with the fixed
interaction of Eq.~\eqref{dt:interaction}.

If only the energies of an initially resonant bath are changed
by at most \(\kappa\) each, take \(d=2\kappa\). Denote the
unperturbed Gibbs weight of \(\mathcal A\) by \(Q_0\).
The unnormalized weights in the numerator can decrease by a
factor \(e^{-\beta\kappa}\), while those in the complement can
increase by \(e^{\beta\kappa}\). Hence
\(Q\ge Q_0/[Q_0+(1-Q_0)e^{2\beta\kappa}]\).

What if the eigenvectors also change? Keep the interaction fixed
and replace \(H_B\) by \(H_B+J\), \(\|J\|_\infty\le\kappa\).
Writing \(\ket{s_j}=\ket j\ket s\), \(\ket{t_j}=\ket j\ket t\),
we see that both the modified bath Hamiltonian and \(K\)
act trivially on the first factor. Up to the known free evolution
the conditional transfer is still exact. Put \(t_0=\pi/(2g)\).
By integrating the derivative of
\(e^{-i(H_{SB}+K+J)(t_0-s)}e^{-i(H_{SB}+K)s}\) from \(0\) to \(t_0\),
the two propagators differ in norm by at most \(\kappa t_0\).
For a nominally matched initial vector the probability of failure
is at most \((\kappa t_0)^2\), since its unperturbed final state
lies entirely in the target. For the unperturbed and perturbed
Gibbs states the sum of the two relative entropies is at most
\(2\beta\kappa\) times their trace distance, as the normalization
constants cancel. By Pinsker's inequality the same sum is at
least four times the square of this distance. Replacing the
initial bath state therefore changes the probability by at most
\(\beta\kappa/2\), giving
\[
 \lambda'(t_0)\ge Q_0\max\{0,1-\kappa^2t_0^2\}-\beta\kappa/2 .
\]

\subsection{Accounting for the change of energy}

In the case of equal energy changes one can implement the
successful part of the pair rotations of Eq.~\eqref{dt:lower}
by including a system storing work. Prepare this additional
system in an energy eigenstate of energy \(E_*\) and rotate
\[
 \ket{s_j,n,E_*}\ \longleftrightarrow\
 \ket{t_j,m(n),E_*+\delta-\omega_n}.
\]
It suffices to include the finitely many indicated energies,
taking \(E_*\) sufficiently large. The pairs are orthogonal,
their energies are equal, and the final energy of the work
storage system is independent of \(j\). Completing by the identity
and tracing out the work storage system therefore reproduces the
desired successful map. This construction uses an additional
resource. The bounds of Sec.~\ref{dt:norm} concern unitaries
on the system and bath alone.

For different \(\Delta_j\) the corresponding final energies
of the work storage system would distinguish the labels.
More generally, including any auxiliary system initially
in a stationary state and enforcing exact conservation of the
enlarged total energy still gives a covariant channel by the
argument of Sec.~SI. Such a channel cannot transfer all these
superpositions exactly with positive probability.

\section{Uncertainty in the time of the interaction}
\label{dt:clock}

For different energy changes the relative phases in
Eq.~\eqref{dt:rabi} depend on the time at which we apply
the interaction. We assume a fixed duration and an unobserved
random displacement \(\tau\) of the pulse center relative to
the clock used for preparation and readout. For the effect of
imperfect timekeeping on quantum control see
Ref.~\cite{XuerebClock2023}. For any nominal unitary \(U_0\)
in the interaction picture, the displaced one is
\(e^{iH_{SB}\tau}U_0e^{-iH_{SB}\tau}\). The distribution of
\(\tau\) is independent of the input. We assume its characteristic
function \(\chi(u)=\mathbb E[e^{-iu\tau}]\) is real and
nonnegative, as for a centered Gaussian of variance \(\sigma^2\),
for which \(\chi(u)=e^{-\sigma^2u^2/2}\).

\subsection{Fidelity without conditioning on successful transfer}

As in Sec.~SIV let \(F_{\rm wc}\) be the minimum squared overlap
with the ideal pure output over pure inputs including a reference.
Write \(d_\diamond\) for the normalized diamond distance from the ideal
channel on the source, i.e.,
\(d_\diamond=\tfrac12\|\cE\circ\iota_S-\mathcal V\|_\diamond\),
where \(\cE\) is averaged over \(\tau\).

\begin{lemma}\label{dt:gramlemma}
Let \(U_0\) act on pairs as in Sec.~\ref{dt:pulse} with nominal
transition amplitudes \(e^{i\theta_n}a_{jn}\),
\(0\le a_{jn}\le1\), where the phase is independent of \(j\).
All unsuccessful amplitudes remain on the initial vectors,
and \(m(n)\ne n\) for each pair. Define
\begin{equation}
 G_{jk}=\chi(\Delta_j-\Delta_k)
        \sum_{n\in\mathcal A}p_na_{jn}a_{kn},\qquad
 f(G)=\min_{x_j\ge0,\ \sum_jx_j=1} x^{\mathsf T}Gx .
 \label{dt:kernel}
\end{equation}
Then \(F_{\rm wc}=f(G)\) and \(d_\diamond=1-f(G)\).
\end{lemma}
\begin{proof}
After tracing out the bath there are no off-diagonal elements
between the initial and final subspaces, since success and
failure have different bath vectors for a given \(n\).
The output in the target is obtained by multiplying each input
matrix element \(jk\) by \(G_{jk}\). The common phase for each
pair cancels, leaving the average of
\(e^{-i(\Delta_j-\Delta_k)\tau}\). The matrix \(G\) is positive
semidefinite, being an average of Gram matrices.

Write a pure input as \(\sum_j\sqrt{x_j}\ket{s_j}\ket{r_j}\)
with normalized, possibly nonorthogonal \(\ket{r_j}\). The
vectors \(\ket{t_j}\ket{r_j}\) are orthonormal. The squared
overlap with the ideal output is \(x^{\mathsf T}Gx\).
In the difference of the ideal and actual states, the initial
block is negative semidefinite and the final block is
\(D_x(\mathbf1\mathbf1^{\mathsf T}-G)D_x\),
where \(D_x=\operatorname{diag}(\sqrt{x_j})\).
The latter has at most one positive eigenvalue, since it is a
rank-one positive matrix minus a positive semidefinite matrix.
The difference is traceless, so half its trace norm is this
eigenvalue, or zero if the difference vanishes.

All entries of the final block are nonnegative. Hence in its
Rayleigh quotient we can take a nonnegative unit vector \(v\).
Putting \(z=D_xv\) gives \(\sum_jz_j\le1\) by Cauchy--Schwarz.
Thus the quotient is bounded above by the maximum of
\(z^{\mathsf T}(\mathbf1\mathbf1^{\mathsf T}-G)z\) on the
probability simplex. Conversely, for any such \(z\), take
\(x=z\) and \(v_j=\sqrt{z_j}\). Maximizing over pure inputs
with a reference gives the normalized diamond distance
\cite{Watrous2018}, proving the claim.
\end{proof}

\subsection{Optimization over the joint unitary}

We now allow any \(U_0\) satisfying Eq.~\eqref{dt:budget},
chosen before \(\tau\) is drawn. Denote by \(F_\varepsilon^*\)
and \(d_\varepsilon^*\) the maximum of \(F_{\rm wc}\) and the
minimum of \(d_\diamond\), respectively.
For the ladder of Eq.~\eqref{dt:separation}, take \(\Gamma>0\).
In Eq.~\eqref{dt:kernel} let \(\mathcal A=\{0,\ldots,N-1\}\),
\(m(n)=n+1\) and \(a_{jn}=r_\varepsilon(|b_{n+1}-b_n-\Delta_j|)\).
Put \(f_0=f(G)\).

\begin{proposition}\label{dt:clockopt}
For every \(\varepsilon\ge0\),
\begin{equation}
 f_0\le F_\varepsilon^*\le\min\{1,f_0+(\varepsilon/\Gamma)^2\},
 \qquad
 1-f_0-(\varepsilon/\Gamma)^2\le d_\varepsilon^*\le1-f_0 .
 \label{dt:near}
\end{equation}
If \(\bra{t_j,m}U_0\ket{s_j,n}=0\) for \(m\ne n+1\), the optima
under this additional restriction are \(f_0\) and \(1-f_0\).
\end{proposition}
\begin{proof}
The rotations with the above sines, now allowed to depend on
\(j\), satisfy Eq.~\eqref{dt:budget}. Lemma~\ref{dt:gramlemma}
gives the attainable values. Conversely, take the input
\(\sum_j\sqrt{x_j}\ket{s_j}\ket j_R\) with orthogonal reference
vectors. Putting \(c_{jmn}=\bra{t_j,m}U_0\ket{s_j,n}\), its
squared overlap after the operation is
\[
 \sum_n p_n\sum_m\mathbb E_\tau
 \left|\sum_jx_j e^{-i\Delta_j\tau}c_{jmn}\right|^2 ,
\]
as the bath phase is common to all \(j\). For \(m=n+1\) we have
\(|c_{jmn}|\le a_{jn}\) by unitarity and the corresponding entry
of the commutator. Since \(\chi\ge0\), these terms contribute at
most \(x^{\mathsf T}Gx\). For each \(j,n\) the column norm of
the commutator gives
\(\sum_{m\ne n+1}|c_{jmn}|^2\le(\varepsilon/\Gamma)^2\).
By convexity of the squared modulus the same upper bound holds
after averaging over \(j,n,\tau\). Choose \(x\) minimizing
\(x^{\mathsf T}Gx\). The measurement of the projector onto the
ideal output for this input gives the lower bound on distance.
Under the additional restriction the second contribution
vanishes.
\end{proof}

\subsection{Two transitions and the visibility of interference}

Take \(a_{1n}=a_{2n}=a_n\) and put \(P=\sum_{n\in\mathcal A}p_na_n^2\).
Prepare \((\ket{s_1}+e^{i\varphi}\ket{s_2})/\sqrt2\) and project
onto \((\ket{t_1}+\ket{t_2})/\sqrt2\). The unconditional probability
and worst-case fidelity are
\begin{equation}
 p_+(\varphi)=\tfrac P2[1+\chi(\Delta_1-\Delta_2)\cos\varphi],
 \qquad F_{\rm wc}=\tfrac P2[1+\chi(\Delta_1-\Delta_2)] .
 \label{dt:fringe}
\end{equation}
The second equality follows from Eq.~\eqref{dt:kernel} since the
minimum is attained at \(x_1=x_2=1/2\). One may vary the width of
the timing distribution at fixed duration. This changes the
visibility while leaving \(P\) unchanged. In contrast, varying
a common loss of the two transitions changes \(P\) while the
ideal visibility remains one whenever \(P>0\).

For \(b_n=nc\), \(\Delta_{1,2}=c\pm h\), \(0<h<c\), and Gaussian
timing uncertainty, the optimum restricted to forward bath
steps in Proposition~\ref{dt:clockopt} is
\begin{equation}
 F_{\varepsilon,\mathrm{forward}}^*=(1-p_N)r_\varepsilon(h)^2
                  \frac{1+e^{-2\sigma^2 h^2}}2 .
 \label{dt:jitter}
\end{equation}
For the rectangular pulse of Eq.~\eqref{dt:interaction} with
these steps and no separate norm constraint, maximizing over
duration replaces \(r_\varepsilon(h)^2\) by
\(4g^2/(4g^2+h^2)\), since both frequencies in
Eq.~\eqref{dt:rabi} coincide. If \(\chi(2h)<1\), no nominal
unitary can give exact conditional transfer after averaging
with positive probability. Indeed, the absolute value of the
transfer coefficient of the off-diagonal element is at most
\(\chi(2h)\sqrt{P_1P_2}\) by Cauchy--Schwarz, where \(P_j\)
is the probability of \(\ket{s_j}\to\ket{t_j}\).
Exact conditional transfer would require both probabilities
and that coefficient to be \(\lambda\).

Finally, suppose \(|\Delta_j-\omega_n|\le d\) for both labels
and every paired \(n\). At the time \(t_*\) in
Eq.~\eqref{dt:robust}, \(f_{jn}(t_*)\ge g/\Omega_*\) and
\(|\Delta_1-\Delta_2|\le2d\). Bounding each entry of \(G\)
from below and minimizing the resulting quadratic at equal
weights gives
\begin{equation}
 \frac{F_{\rm wc}(t_*)}{Q}=\frac{1-d_\diamond(t_*)}{Q}
 \ge \frac{4g^2}{4g^2+d^2}\frac{1+e^{-2\sigma^2d^2}}{2}.
 \label{dt:worst}
\end{equation}
If the allowed cases include a common bath step \(c>d\)
and losses \(c\pm d\), the preceding pulse calculation shows
that the right-hand side is also an upper bound on the worst-case
normalized fidelity at any duration. This establishes the
optimal guarantee for a rectangular pulse with fixed \(g\)
when the duration must be chosen without knowing the individual
mismatches.

\end{document}